\documentclass[lettersize,journal]{IEEEtran}
\usepackage{amsmath,amsfonts}
\usepackage{algorithmic}
\usepackage{algorithm}
\usepackage{array}
\usepackage{textcomp}
\usepackage{stfloats}
\usepackage{url}
\usepackage{verbatim}
\usepackage{graphicx}
\usepackage{cite}
\usepackage{orcidlink}
\usepackage{xcolor}
\usepackage{amssymb}
\usepackage{subcaption}
\usepackage{caption}
\usepackage{booktabs}
\usepackage{tabularx}
\usepackage{multirow}

\graphicspath{{figures/}{./}}

\begin{document}

\title{Understanding Distribution Structure on Calibrated Recommendation Systems: A Study on Genre-Based Movie Recommendation}

\author{Diego Corr{\^e}a da Silva\,\orcidlink{0000-0001-7132-1977},
Denis Robson Dantas Boaventura\,\orcidlink{0000-0003-2771-1710},
Mayki dos Santos Oliveira\,\orcidlink{0009-0007-4680-2868},
Eduardo Ferreira da Silva\,\orcidlink{0000-0001-8911-5805},
Joel Machado Pires\,\orcidlink{0000-0002-8428-3516},
Frederico Araújo Durão\,\orcidlink{0000-0002-7766-6666},
~\IEEEmembership{University of Klagenfurt, Austria},
~\IEEEmembership{Institute of Computing,~Federal University of Bahia, Brazil}
\thanks{Corresponding author is Diego Corr{\^e}a da Silva. diego.correa@aau.at}
\thanks{Manuscript received April 19, 2021; revised August 16, 2021.}}

\markboth{IEEE Transactions on Big Data, VOL. xx, NO. xx, OCTOBER xx}%
{Shell \MakeLowercase{\textit{et al.}}: A Sample Article Using IEEEtran.cls for IEEE Journals}

\maketitle

\begin{abstract}
Traditional recommender systems generate lists of the most relevant items for a user's profile and may omit less prominent aspects of the user's preferences. Calibrated recommender systems address this issue by using the user's preference distribution as the target of the recommendation list. Along a calibrated recommendation pipeline, each user is represented by three $|G|$-dimensional distributions, where $|G|$ is the number of genres: the preference distribution, the candidate-item distribution, and the distribution of the recommendation list. This paper investigates the structure of these distributions. We fit fifteen labeling models (partition, mixture, density-based, and outlier-detection models) on the preference distributions of three movie datasets, project the users of every later stage onto the groups found on the preferences, and assess group preservation with matching-invariant measures, of which the ARI and the AMI are also chance-corrected, cohesion with the Silhouette coefficient, and reproducibility across folds, with dispersion and approximate statistical tests over five folds. The genre distributions show a weak and coarse structure: almost all partition and mixture models find two to four groups with a Silhouette of at most 0.32, reproducible for partition models on the larger datasets and dominated by the presence of rare single-genre categories, which the class-weighted strategy used to derive the distributions emphasizes over the importance of a genre. After candidate generation, the users' assignments to the preference groups agree only at chance level and concentrate in one group, although the users do not always become more similar; the uncalibrated top-10 list does not recover the assignments, and calibration restores a large part of them, to an extent that depends on the recommender, while, with the divergence used, calibration weights from 0.1 to 1.0 replace part of the recommended items but keep the genres of the lists and their miscalibration, and have no further structural effect. Outlier detectors monitor atypical users but do not describe groups, and stability alone is not evidence of structural understanding. We release the protocol and provide guidance on which labeling model to use for which monitoring purpose.
\end{abstract}


\section{Introduction}
\label{sec:intro}

Traditional recommender systems commonly generate recommendations with \textit{miscalibration}~\cite{Lin:2020:Collaborative}: the recommendation lists do not reflect the user's preference distribution, and the user's dominant area of interest overwhelms the less dominant ones. This overspecialization can place the user in a filter bubble or an echo chamber~\cite{Kamishima:2012:Bubble}, since the user has few options outside the dominant area, which in turn becomes more dominant. Calibrated recommender systems \cite{Kaya:2019:Intent, Abdollahpouri:2021:POP, Naghiaei:2022:Towards, Silva:2022:benchmark, Steck:2018:Calib, Silva:2025:Timeaware} address this issue and have been shown to improve objectives such as diversity~\cite{Kaya:2019:Intent}, control of popularity bias~\cite{Abdollahpouri:2021:POP}, item coverage~\cite{Naghiaei:2022:Towards}, precision~\cite{Silva:2022:benchmark}, and miscalibration~\cite{Steck:2018:Calib}.

To illustrate, if a user's preference distribution indicates 65\% for sci-fi and 35\% for adventure, an ideally calibrated recommendation list reflects these proportions. The preference distribution is the target of the list, so that the user's less dominant categories also receive exposure.

The preference distributions can be derived from features such as genres~\cite{Steck:2018:Calib}, sub-profiles~\cite{Kaya:2019:Intent}, and item popularity~\cite{Abdollahpouri:2021:POP}. Genre-based distributions are the most common and have been shown to improve multiple objectives~\cite{Steck:2018:Calib, Kaya:2019:Intent, Seymen:2021:Constraint, Silva:2021:Exploiting}. Together, the distributions of all users form a $|G|$-dimensional space, where $|G|$ is the number of genres, and their structure---whether users form groups, how many, and how well separated---can be analyzed with labeling models such as clustering, mixture, density-based, or outlier-detection algorithms. Clustering algorithms group users by their proximity~\cite{Arthur:2007:SODA}, fuzzy algorithms compute a degree of membership in each group~\cite{Dias:2019:Fuzzy}, and hierarchical algorithms merge groups into a tree of nested clusters~\cite{Schubert:2021:LWDA}.

To the best of our knowledge, prior work has not examined the structure of users' preference distributions in calibrated recommendation. In \cite{Starychfojtu:2021:Recepies}, genre information is used to build recommendation lists with the Fuzzy D'Hondt algorithm, but the authors do not examine whether the distributions have a fuzzy structure. The studies in \cite{Abdollahpouri:2019:Unfairness, Naghiaei:2022:UnfairnessBook} categorize users into three groups (niche, blockbuster, and diverse) from the share of popular items in their profiles, a one-dimensional criterion that does not extend to $|G|$-dimensional distributions. Moreover, the calibration metrics~\cite{Steck:2018:Calib, Silva:2021:Exploiting} compare the distributions of each user in isolation and cannot reveal whether the recommendation process moves users away from users with similar preferences.

A calibrated recommender system produces three kinds of distributions for each user: (1) the preference distribution (PREF), derived from the historical interactions; (2) the candidate-item distribution (CAND), derived from the candidates produced by a traditional recommender algorithm (e.g., SVD, BPR, or ALS); and (3) the distribution of the recommendation list, either uncalibrated ($\lambda=0$) or calibrated ($\lambda>0$). Our investigation is guided by three research questions:
\begin{itemize}
    \item \textbf{RQ1:} How many groups do the genre-based preference distributions contain, and how cohesive and reproducible are they?
    \item \textbf{RQ2:} To what extent do users keep their preference group in the candidate-item distribution and in the uncalibrated and calibrated recommendation lists?
    \item \textbf{RQ3:} At which stage of the pipeline does the structure change, and does the calibration weight $\lambda$ affect it?
\end{itemize}

To answer them, we fit fifteen established labeling models---partition, mixture, density-based, and outlier-detection models---on the preference distributions of three movie datasets, project the users of every later stage onto the groups found on the preferences, and assess group preservation with {measures that do not depend on how the groups are numbered, two of them corrected for chance (ARI, AMI) and one not (B-cubed F1), cohesion with the Silhouette coefficient, and the reproducibility of the structure across folds. All measures are reported with their dispersion over five folds and tested statistically; because the folds share interactions, the intervals and tests are approximate.

This study is an empirical analysis rather than an algorithmic proposal. We deliberately use established labeling algorithms and evaluation measures, so that the structures we report reflect properties of the distributions rather than of a new method, and so that the analysis can be reproduced with standard tools. Its novelty lies in the questions it addresses and in a stage-wise protocol that makes them measurable. The main contributions are:

\begin{itemize}
    \item To the best of our knowledge, the first systematic analysis of the structure of genre-based user distributions in calibrated recommendation, with 15 labeling models, three recommenders, and three movie datasets. The distributions show a weak and coarse structure (two to four groups with a Silhouette of at most 0.32 for almost all partition and mixture models), reproducible for partition models on the larger datasets and dominated by the presence of rare single-genre categories, which the class-weighted strategy emphasizes; fine-grained structures are neither cohesive nor reproducible.
    \item A stage-wise structural evaluation protocol that labels all stages with a single model fitted on the preferences, compares them with matching-invariant measures, chance-corrected (ARI, AMI) or not (B-cubed F1), separates descriptive quality (cohesion, non-triviality, reproducibility) from stability, and attributes structural change to candidate generation, truncation, and calibration (Section~\ref{sec:protocol}).
    \item Empirical evidence that, in the evaluated setting, candidate generation erases the users' group membership (ARI at chance level, with more users assigned to one group), although it does not always make the users more similar to each other, that the uncalibrated top-10 list does not recover it, and that calibration restores a large part of it, bounded by the candidates (70\%--98\% of the users return to their group, depending on the recommender), whereas, with the $C_{emanon2}$ divergence, weights from $\lambda=0.1$ to 1.0 replace part of the recommended items but keep the genres of the lists and their miscalibration, and have no further structural effect.
    \item Practical guidance on which labeling model to use for which monitoring purpose, and an analysis of the run time of the protocol up to 64 thousand users and 384 genres (Sections~\ref{sec:scalability} and \ref{sec:implications}).
\end{itemize}

The remainder of this paper is organized as follows. Section~\ref{sec:related_work} reviews related work, Sections~\ref{sec:related} and~\ref{sec:back} present the calibration method and the derivation of the distributions, Section~\ref{sec:proposal} presents the labeling models and the evaluation protocol, Section~\ref{sec:setup} describes the experimental setup, Section~\ref{sec:final_results} presents and discusses the results, and Section~\ref{sec:final} concludes the paper.

\section{Related Work}
\label{sec:related_work}
This section reviews the literature on fairness in recommender systems, focusing on algorithmic bias and on calibration techniques that align recommendations with user preferences and promote fairness.

\subsection{Fairness}
\label{sec:fairness}
Fairness in recommender systems has become a crucial area of study, driven by the growing awareness that algorithms can perpetuate or even amplify existing biases. Research in this field focuses on identifying, measuring, and mitigating the disparate treatment of users or the unfair exposure of items.

The research \cite{Abdollahpouri:2019:Unfairness} examines unfairness in recommender systems by grouping users into niche, diverse, and blockbuster-focused categories based on item popularity, an analysis restricted to a single dimension. The study in \cite{Naghiaei:2022:UnfairnessBook} employs the same groups for book recommendations.

Recent research addresses systemic distortions in recommendations by focusing on both user-level stereotyping and item-level exposure. The framework in \cite{Yongsu:2024} defines stereotyping as overgeneralization based on group membership and decomposes recommendation error into bias (systematic distortion) and variance (stereotyping). Their analysis shows that simpler algorithms disproportionately affect minority groups or users with atypical tastes, although oversampling can mitigate these effects. Complementary to this, \cite{Abdollahpouri:2021} introduces a post-processing framework for aggregated diversification that promotes fairness for item providers. By calibrating recommendations toward a target distribution that favors niche items while accounting for individual users' tolerance for diversity, this approach manages the trade-off between platform fairness goals and recommendation relevance.

These works categorize users with one-dimensional measures, such as popularity, or decompose aggregated errors; they do not investigate the multidimensional structure of the users' distributions. In contrast, we do not predefine user groups based on a single feature. We apply labeling models to discover the structure that emerges from users' genre distributions, measure its reproducibility, and track whether users remain in their group throughout the recommendation pipeline.

Our evaluation of group preservation is related to the literature on clustering stability, which assesses a clustering by the agreement between the partitions obtained from perturbed versions of the data~\cite{Lange:2004:Stability, vonLuxburg:2010:Stability}, and on the comparison of partitions with matching-invariant measures, either corrected for chance~\cite{Hubert:1985:ARI, Vinh:2010:AMI} or not~\cite{Amigo:2009:BCubed}. Here, the perturbation is not a resampling of the data, but the transformation of each user's distribution by the stages of a recommender system.

\subsection{Calibration}
\label{sec:calibration}
A calibrated recommendation system is a multi-objective recommender system (MORS)~\cite{Jannach:2022:MORS}. A MORS aims to create recommendation lists that go beyond relevance or similarity, optimizing objectives such as diversity, novelty, serendipity, item coverage, personalization, and calibration \cite{Silva:2023:Novel}. In particular, a calibrated recommender system uses the user's preference distribution as the target of the recommendation list, aiming to replicate it as closely as possible. Several studies~\cite{Silva:2021:Exploiting, Yifan:2022:Survey, Evaggelia:2021:Overview, Deldjoo:2022:Survey, Yunqi:2022:Survey} point to calibration as a means of promoting fairness.

Steck~\cite{Steck:2018:Calib} proposed a calibrated recommendation method to balance recommendation relevance and calibration. The method extracts a target distribution from the user's preferences, derived from ratings assigned to items and their genres, and combines the recommender algorithm's predicted scores with genre information to build the list. The results show that calibration reduces the discrepancy between the distributions at the cost of some precision.

da Silva et al.~\cite{Silva:2021:Exploiting} develop two metrics to evaluate calibrated recommendations that account for the rank position and aggregate the differences between distributions into a single value. The Mean Absolute Calibration Error (MACE) evaluates the absolute differences, and the Mean Rank MisCalibration (MRMC) measures miscalibration along the ranking with the chosen divergence or similarity measure. For both metrics, lower values indicate a better list. In contrast to \cite{Steck:2018:Calib}, the authors use the original user scores, and their results show that calibrated recommendations can increase precision.

Souza and Manzato \cite{Souza:2024} propose a two-step post-processing calibration to mitigate popularity bias and genre unfairness. Their method first adjusts the candidate lists to the user's popularity preferences, then calibrates the genres using the Kullback-Leibler (KL) divergence and tunable trade-off weights in both stages. Addressing the temporal aspect of preferences, \cite{Lin:2024} challenges the assumption of static user interests, identifying the most relevant time window of interactions to optimize both accuracy and miscalibration.

Kleinberg et al. \cite{Kleinberg:2024} address calibration under decaying user attention, in which top-ranked items receive disproportionate attention. For single-genre items, they use a bin-packing analysis to match attention weights to user preferences, whereas for multi-genre items, they employ constrained submodular optimization; calibration is quantified with new overlap measures. da Silva et al. \cite{Silva:2025:Timeaware} address the static-preference assumption and the inaccurate representation of multi-attribute items using temporal techniques that prioritize recent interactions and the Global-Local Entropy-Based (GLEB) approach, which balances the importance of an attribute within an item against its weight across the whole user profile.

da Silva and Jannach~\cite{Silva:2025:Survey} survey the state of the art in calibrated recommendations since 2018, as well as earlier studies that introduced related ideas. The survey highlights that no existing research explicitly explores the structure of the user preference distribution.

These studies have advanced calibration with new metrics, optimizations, and temporal factors. However, they assess calibration by its final outcome and do not investigate whether the multidimensional distributions follow identifiable patterns along the process. Our research addresses this gap by analyzing the structure of the preference, candidate-item, and recommendation-list distributions.

\section{Calibration Method}
\label{sec:related}

Steck \cite{Steck:2018:Calib} initiated research on calibrated recommendation, proposing two distributions: $P(g|u)$, derived from user $u$'s preferences, and $Q(g|u)$, derived from $ u$'s recommendation list. We use the class weighted strategy (CWS) of \cite{Silva:2021:Exploiting, Silva:2022:benchmark}, in which the value of each genre $g$ is the weighted mean of the share $p(g|i)$ of $g$ in the items of $u$ that have $g$:

\begin{equation}\label{eq:weighted_distribution_p}
P(g|u) = \frac{\sum_{i \in I(u),\, g \in G(i)} w_{u,i}\cdot p(g|i)}{\sum_{i \in I(u),\, g \in G(i)} w_{u,i}},
\end{equation}

\begin{equation}\label{eq:weighted_distribution_q}
Q(g|u) = \frac{\sum_{i \in L(u),\, g \in G(i)} w_{r(i)}\cdot p(g|i)}{\sum_{i \in L(u),\, g \in G(i)} w_{r(i)}},
\end{equation}

\noindent where $I(u)$ is the set of items in the preferences of $u$, $G(i)$ is the set of genres of item $i$, $w_{u,i}$ is the feedback of $u$ on $i$, $p(g|i) = 1/|G(i)|$ is the share of genre $g$ in $i$, $L(u)$ is the recommendation list of $u$, and $w_{r(i)}$ is the score predicted by the recommender algorithm for $i$. A genre that does not occur in the items of $u$ has value zero, and a genre that occurs only in items with zero feedback receives the value $10^{-5}$. Because each genre is normalized by its own denominator, the values lie in $[0,1]$ but do not sum to one (Table~\ref{tab:target_weighted_strategy_example}). To avoid zero values in $Q$, the realized distribution is mixed with the target distribution with a small weight $\alpha$ (usually $0.01$):
\begin{equation}\label{eq:weighted_distribution_tildeq}
\tilde{Q}(g|u) = (1-\alpha)\cdot Q(g|u) + \alpha \cdot P(g|u).
\end{equation}

Most studies on calibrated recommendations use genre-based distributions \cite{Steck:2018:Calib, Silva:2021:Exploiting, Naghiaei:2022:Towards}. Other works, such as \cite{Kaya:2019:Intent} and \cite{Abdollahpouri:2021:POP}, use sub-profiles and popularity groups instead of genres. Thus, the calibration framework can, in principle, use any item category or tag, although the structural findings of this study concern genre-based distributions only.

To measure how calibrated $\tilde{Q}(g|u)$ is with respect to $P(g|u)$, Steck~\cite{Steck:2018:Calib} uses the Kullback-Leibler divergence. Subsequently, the work in \cite{Silva:2022:benchmark} shows that other similarity or divergence measures can be used. The authors implement 57 measures and conclude that the following one can double the precision:
\begin{equation}\label{eq:vicisSymmetricChiSquareEmanon2}
C_{emanon2}(P, \tilde{Q}) = \sum_{g}^{G} \frac{(P(g|u) - \tilde{Q}(g|u))^2}{\min(P(g|u), \tilde{Q}(g|u))^2},
\end{equation}
\noindent where zero values are replaced by $10^{-5}$.

As a multi-objective recommender system (MORS)~\cite{Jannach:2022:MORS}, a calibrated recommendation system builds the list with two objectives: calibration and relevance. Following \cite{Silva:2022:benchmark}, the relevance of a list $L=(i_1,\dots,i_k)$ of length $k$ is measured with the Normalized Discounted Cumulative Gain of the predicted scores:
\begin{equation}\label{eq:dcg}
DCG(L) = \sum_{j=1}^{k}\frac{2^{w_{r(i_j)}} - 1}{\log_{2}(j + 1)},
\end{equation}
\begin{equation}\label{eq:ndcg}
S_{ndcg}(L) = \frac{DCG(L)}{DCG(L^{ideal})},
\end{equation}
\noindent where $i_j$ is the item at position $j$ and $L^{ideal}$ contains the same $k$ items as $L$, sorted by decreasing predicted score, so its item pool is the list itself, not the candidate set ($S_{ndcg}(L)=0$ if $DCG(L^{ideal})=0$, which did not occur in our experiments). The normalization bounds the relevance term in $[0,1]$ but, because the ideal list has the same items, it measures whether $L$ follows the order of the predicted scores, not how high they are: $S_{ndcg}(L)=1$ for every list in decreasing order of score, and $S_{ndcg}(L)<1$ only when an item is placed below one with a lower score. The state of the art commonly combines both objectives with the linear trade-off proposed in \cite{Steck:2018:Calib}:
\begin{equation}\label{eq:tradeoff}
L^* = \underset{ L,\ |L| = N}{\arg\max}\ (1-\lambda) \cdot S_{ndcg}(L) - \lambda \cdot C_{emanon2}(P,\tilde{Q}(L)),
\end{equation}

\noindent where $L^*$ is the calibrated list and $\lambda \in [0, 1]$ is the trade-off weight. When $\lambda = 0$, the list is built by relevance only and, with the greedy selection described below, it is the top-$N$ list of the recommender algorithm; when $\lambda = 1$, it is built by calibration only. Most studies use constant values for all users, such as $0.0, 0.1, \dots, 1.0$~\cite{Kaya:2019:Intent}; da Silva et al.~\cite{Silva:2021:Exploiting} present two methods for personalized weights. Unlike $S_{ndcg}$, $C_{emanon2}$ is unbounded and, because of the $10^{-5}$ floor, can reach values of several orders of magnitude; therefore, any $\lambda>0$ gives a large weight to calibration (Section~\ref{sec:manipulation}). Other formulations have been proposed: Calib-Opt~\cite{Seymen:2021:Constraint}, a logarithmic regulator based on the user bias~\cite{Silva:2022:Protocol}, and CCL~\cite{Naghiaei:2022:Towards}, which adds item diversity.

To select the items of the list, Steck~\cite{Steck:2018:Calib} uses a greedy algorithm, the Surrogate Submodular, which fills the list position by position. At position $k$, each remaining candidate $i$ is appended to the current list $L_{k-1}$, and Equation~\ref{eq:tradeoff} is evaluated on the partial list $(L_{k-1}, i)$, with $S_{ndcg}$ and $\tilde{Q}$ recomputed for every candidate, so the denominator of Equation~\ref{eq:ndcg} is the ideal ordering of the same $k$ items. The candidate with the largest value is added, and ties are broken in favor of the first candidate in decreasing order of predicted score. With $\lambda = 0$, all candidates reach $S_{ndcg}=1$ at the first position and, at each later position, every candidate whose score does not exceed that of the last selected item reaches it as well; the tie-breaking rule then selects the highest-scored remaining candidate. The top-$N$ list is thus recovered through the tie-breaking order, not because $S_{ndcg}$ rewards high scores. With $\lambda>0$, the relevance term only penalizes placing an item below one with a lower score; once an item with a lower score is selected for calibration, it therefore favors candidates with even lower scores (Section~\ref{sec:manipulation}). Other studies select items with Fuzzy D'Hondt~\cite{Starychfojtu:2021:Recepies}, Top-Z~\cite{Zhao:2020:Distortion, Zhao:2021:Rabbit}, branch \& bound~\cite{Seymen:2021:Constraint}, or minimum-cost flow~\cite{Abdollahpouri:2023:MinCost}.

\section{Distribution Derivation}
\label{sec:back}
\begin{figure*}[!ht]
    \centering
    \includegraphics[width=\linewidth]{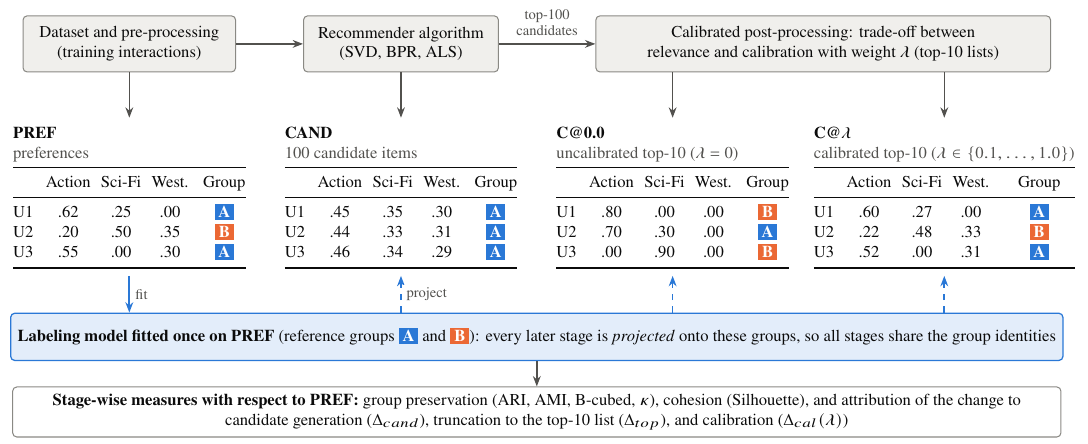}
    \caption{Top: the distributions produced along the calibrated recommendation pipeline and analyzed in this study: the preference distribution (PREF), the distribution of the 100 candidate items (CAND), the distribution of the uncalibrated top-10 list (C@0.0), and the distributions of the calibrated top-10 lists (C@$\lambda$, $\lambda \in \{0.1, \dots, 1.0\}$). Each row is a user and each column a genre. Bottom: the stage-wise evaluation protocol (Section~\ref{sec:protocol}). A labeling model is fitted once on PREF, and users at each later stage are projected onto its groups; group preservation and cohesion are then measured with respect to PREF. The values and groups are illustrative.}
    \label{fig:proposal}
\end{figure*}

This section explains how the distributions are derived from the data, using the genre approach and the class-weighted strategy, as in \cite{Steck:2018:Calib, Kaya:2019:Intent, Silva:2021:Exploiting}. Tables \ref{tab:genres_approach_example}, \ref{tab:target_weighted_strategy_example}, and \ref{tab:weighted_distribution} present an example.

Table \ref{tab:genres_approach_example} shows the share of each genre in three items. The column $w_{u, i}$ is the feedback of a hypothetical user $u$ on each item $i$.

\begin{table}[ht!]
    \centering
    \caption{An example of a genre proportion extraction.}
    \label{tab:genres_approach_example}
    \begin{tabular}{rcc}
        \hline
        \textbf{Item} & \textbf{p(g$|$i)} & \textbf{$w_{u,i}$} \\
        \hline
        Three Musketeers & \begin{tabular}[c]{@{}c@{}}$Adventure=1;p(g|i)=\frac{1}{2}=0.5$\\ $Comedy=1;p(g|i)=\frac{1}{2}=0.5$\end{tabular} & 5 \\
        & & \\
        The Whale & $Drama=1;p(g|i)=\frac{1}{1}=1$ & 4 \\
        & & \\
        Batman & \begin{tabular}[c]{@{}c@{}}$Action=1;p(g|i)=\frac{1}{4}=0.25$ \\ $Adventure=1;p(g|i)=\frac{1}{4}=0.25$\\ $Crime=1;p(g|i)=\frac{1}{4}=0.25$\\ $Drama=1;p(g|i)=\frac{1}{4}=0.25$\end{tabular} & 4 \\
        \hline
    \end{tabular}\\
\end{table}

Table \ref{tab:target_weighted_strategy_example} applies Equation~\ref{eq:weighted_distribution_p}. For Adventure, the numerator is $5\cdot0.5 + 4\cdot 0.25 = 3.5$, and the denominator is the sum of the feedback of the items with Adventure, $5 + 4 = 9$ (``Three Musketeers'' and ``Batman''); the value is $3.5/9 = 0.389$. A genre that is absent from an item contributes neither to the numerator nor to the denominator.

\begin{table}[h!]
    \centering
    \caption{Computation of each genre in each movie.}
    \label{tab:target_weighted_strategy_example}
    \begin{tabular}{ccccc}
        \hline
        \textbf{Genre} & \textbf{\begin{tabular}[c]{@{}c@{}}Three \\ Musketeers\end{tabular}} & \textbf{\begin{tabular}[c]{@{}c@{}}The \\ Whale\end{tabular}} & \textbf{Batman} & \textbf{P(g$|$u)} \\
        \hline
        $Action$    & --          & --        & 4$\cdot$0.25 & 1/4=0.250 \\
        $Adventure$ & 5$\cdot$0.5 & --        & 4$\cdot$0.25 & 3.5/9=0.389 \\
        $Comedy$    & 5$\cdot$0.5 & --        & --           & 2.5/5=0.500 \\
        $Crime$     & --          & --        & 4$\cdot$0.25 & 1/4=0.250 \\
        $Drama$     & --          & 4$\cdot$1 & 4$\cdot$0.25 & 5/8=0.625 \\
        \hline
    \end{tabular}\\
\end{table}

Table \ref{tab:weighted_distribution} shows the values of $P$, of a hypothetical $Q$, and of $\tilde{Q}$ ($\alpha=0.01$). Romance and Sci-fi are zero because they do not belong to any item of the hypothetical user.

\begin{table}[h!]
    \centering
    \caption{Final distribution values.}
    \label{tab:weighted_distribution}
    \begin{tabular}{rccc}
        \hline
        \textbf{Genres} & \textbf{$P$} & \textbf{$Q$} & \textbf{$\tilde{Q}$} \\
        \hline
        \textbf{Action}    & 0.250 & 0.0   & 0.00250 \\
        \textbf{Adventure} & 0.389 & 0.350 & 0.35039 \\
        \textbf{Comedy}    & 0.500 & 0.563 & 0.56237 \\
        \textbf{Crime}     & 0.250 & 0.400 & 0.39850 \\
        \textbf{Drama}     & 0.625 & 0.500 & 0.50125 \\
        \textbf{Romance}   & 0.0   & 0.0   & 0.0 \\
        \textbf{Sci-fi}    & 0.0   & 0.0   & 0.0 \\
        \hline
    \end{tabular}\\
\end{table}

Figure \ref{fig:proposal} shows where the distributions are produced. The first is the users' preference distribution (PREF), obtained with Equation~\ref{eq:weighted_distribution_p} from the binarized training and validation interactions (Section~\ref{sec:setup}). The second is the candidate-item distribution (CAND), obtained from the 100 candidate items produced by the recommender algorithm. The third is the distribution of the top-10 list produced by the calibrated method for each trade-off weight; for $\lambda=0$ (C@0.0) it is the list of a traditional recommender, and for $\lambda>0$ it is a calibrated list. CAND and the lists are computed with Equation~\ref{eq:weighted_distribution_q}, with the predicted score of each item as its weight (Section~\ref{sec:hyperparameters}); they are the realized distributions $Q$, without the mixing of Equation~\ref{eq:weighted_distribution_tildeq}, which is used only inside the calibration objective. At every stage, a user is a row and a genre is a column of a $|U|\times|G|$ matrix.

\section{Understanding Distribution Structure}
\label{sec:proposal}
This study investigates the structure of the distributions of calibrated recommender systems by labeling the users with fifteen established models. Since they produce different kinds of labelings, we organize them into four families.

\textit{Partition models} assign every user to one of $k$ groups: \textbf{K-Means}, which partitions the data around $k$ centroids \cite{Arthur:2007:SODA}; \textbf{Bisecting K-Means (BKM)}, a hierarchical variant that iteratively splits clusters \cite{Di:2018:Bisecting}; \textbf{Agglomerative} clustering (Ward linkage), which merges users bottom-up into a dendrogram \cite{Schubert:2021:LWDA}; \textbf{Spectral} clustering, which partitions a similarity graph of the users \cite{Damle:2018:Spectral}; \textbf{Birch}, which summarizes the users in a tree of sub-clusters that are then merged into $k$ groups \cite{Zhang:1996:BIRCH}; and \textbf{Fuzzy C-Means (FCM)}, which computes a degree of membership of each user in each group and assigns the user to the group of highest membership \cite{Dias:2019:Fuzzy}.

\textit{Mixture models} describe the users as a mixture of $k$ Gaussian components and assign each user to the most probable one: the \textbf{Gaussian Mixture (GM)} \cite{YANG20123950}, and the \textbf{Bayesian Gaussian Mixture (BGM)}, fitted with variational inference, which can leave components empty \cite{Roberts:1998:Bayesian}.

\textit{Density models} find dense regions and leave users in sparse regions as noise: \textbf{DBSCAN} \cite{Ester:1996:DBSCAN, Schubert:2017:DBSCAN} and \textbf{OPTICS} \cite{Ankerst:1999:Optics}. The number of groups is not a parameter of these models.

\textit{Outlier detectors} estimate the support of the distribution and flag the users outside it: \textbf{Isolation Forest (IF)} \cite{Liu:2008:IF}, \textbf{Local Outlier Factor (LOF)} \cite{Breunig:2000:LOF}, \textbf{One-Class SVM (OCSVM)} \cite{scholkopf2001estimating}, its linear version trained with stochastic gradient descent (\textbf{OCSVM-SGD}), and the \textbf{Elliptic Envelope (EE)} \cite{Peter:1999:Envelope}. Their output is a partition into typical and atypical users, not a description of preference groups. We keep them in the study as monitors of atypicality and analyze them separately from the models that describe groups; to make them comparable, all of them flag the same share of users (10\%) on the preference distribution.

\subsection{Stage-wise Structural Evaluation Protocol}
\label{sec:protocol}
Let $X^{(s)} \in \mathbb{R}^{|U| \times |G|}$ be the matrix of user distributions at stage $s \in \mathcal{S} = \{\mathrm{PREF}, \mathrm{CAND}, C@0.0, C@0.1, \dots, C@1.0\}$. All matrices have the same users and genres in the same order. The protocol has three steps.

\textit{Reference structure.} Each labeling model is fitted once on $X^{\mathrm{PREF}}$ (Fig.~\ref{fig:proposal}, bottom). The preference distribution is the reference because it is the target that calibration aims to reproduce.

\textit{Projection.} The users of every stage, PREF included, are assigned to the reference groups, producing $y^{(s)}$. Models with out-of-sample prediction (partition models other than Agglomerative and Spectral, mixture models, and outlier detectors) use it directly. Agglomerative and Spectral assign each user to the reference group closest to its centroid. DBSCAN assigns a user to the group of the nearest core user of the reference within $\varepsilon$, and to noise otherwise, which is its own membership rule; OPTICS assigns a user to the group of the nearest grouped reference user $v$ if the distance is at most the core distance of $v$, and to noise otherwise. Because all stages are labeled by the same fitted model, they share the group identities: user $u$ keeps their group at stage $s$ if and only if $y^{(s)}_u = y^{\mathrm{PREF}}_u$. We use the projected PREF labels $y^{\mathrm{PREF}}$, rather than the labels obtained during fitting, as the reference, so that comparisons reflect changes in the distributions rather than projection error; the agreement between the two (projection fidelity) is reported.

\textit{Measures.} Group preservation between $y^{\mathrm{PREF}}$ and $y^{(s)}$ is measured with four measures:
\begin{itemize}
    \item the Adjusted Rand Index (ARI) \cite{Hubert:1985:ARI}, our primary measure, which counts the pairs of users grouped together or apart in both labelings and is corrected for chance: 1 for identical groupings, 0 for the agreement expected between independent labelings with the same group sizes;
    \item the Adjusted Mutual Information (AMI) \cite{Vinh:2010:AMI}, its information-theoretic counterpart, also corrected for chance;
    \item the B-cubed F1 \cite{Amigo:2009:BCubed}, the harmonic mean of the per-user precision $\frac{1}{|U|}\sum_u \frac{|\{v: y^{(s)}_v=y^{(s)}_u \wedge y^{\mathrm{PREF}}_v=y^{\mathrm{PREF}}_u\}|}{|\{v: y^{(s)}_v=y^{(s)}_u\}|}$ and the symmetric recall;
    \item the pair-counting Jaccard index $N_{11}/(N_{11}+N_{10}+N_{01})$, where $N_{11}$ is the number of pairs of users grouped together in both labelings and $N_{10}$, $N_{01}$ the pairs grouped together in only one of them.
\end{itemize}
These four measures depend only on which users are grouped together, so they are invariant to how the groups are numbered and do not require matching groups across labelings. Unlike the ARI and the AMI, the B-cubed F1 and the pair-counting Jaccard are not corrected for chance, and their value for independent labelings depends on the group sizes: the expected B-cubed precision is approximately $\sum_k \pi_k^2$, where $\pi_k$ is the share of users in reference group $k$, and the recall is the same sum over the groups of stage $s$, so independent labelings reach a B-cubed F1 of about 0.82 with a 90/10 split and 0.50 with two balanced groups. These two measures are therefore not comparable across models with different group sizes, and our conclusions rely on the ARI. Because the group identities are shared, we also report the share of users who keep their group (retention), its chance-corrected version, Cohen's $\kappa$ \cite{Cohen:1960:Kappa}, and the per-group Jaccard $\frac{1}{K}\sum_{k}\frac{|\{u: y^{\mathrm{PREF}}_u=k\}\cap\{u: y^{(s)}_u=k\}|}{|\{u: y^{\mathrm{PREF}}_u=k\}\cup\{u: y^{(s)}_u=k\}|}$. For the outlier detectors and the density models, we also report the Jaccard index between the sets of flagged (atypical or noise) users at PREF and at stage $s$, along with the expected chance value for two independent sets of the same size.

Structural cohesion is measured with the signed Silhouette coefficient \cite{ROUSSEEUW:1987:JCAM} with the Euclidean distance, $SC(s) = \mathrm{Silhouette}(X^{(s)}, y^{(s)})$, computed without the noise users; it ranges from $-1$ to $1$ and is undefined when fewer than two groups are occupied. The total change in cohesion from PREF to a list with trade-off weight $\lambda$ is attributed to three stages of the pipeline:
\begin{equation}\label{eq:attribution}
\begin{split}
\Delta_{cand} &= SC(\mathrm{CAND}) - SC(\mathrm{PREF}),\\
\Delta_{top} &= SC(C@0.0) - SC(\mathrm{CAND}),\\
\Delta_{cal}(\lambda) &= SC(C@\lambda) - SC(C@0.0),
\end{split}
\end{equation}
where $\Delta_{cand}$, $\Delta_{top}$, and $\Delta_{cal}(\lambda)$ are the changes induced by candidate generation, by the truncation of the candidates to the top-10 list, and by calibration; a positive $\Delta_{cal}(\lambda)$ indicates that calibration restores cohesion. The changes in group preservation are analyzed in the same way. Because the group measures show whether users keep their reference group but not whether they become closer to each other, we also report, as a direct measure of dispersion, the mean Euclidean distance between the users' distributions at each stage.

\subsection{Descriptive Quality versus Stability}
\label{sec:quality_stability}
A structure can be stable without describing anything: the labeling that places all users in one group is perfectly preserved by any pipeline. We therefore evaluate two properties separately. \textit{Descriptive quality} is assessed on the preference distribution by (i) the cohesion of the groups (Silhouette at PREF); (ii) their non-triviality, measured by the effective number of groups $N_{\mathrm{eff}}=\exp(-\sum_k \pi_k \log \pi_k)$, where $\pi_k$ is the share of users in group $k$, and by the share of the largest group; and (iii) their reproducibility, the ARI between the PREF labelings obtained in two different folds, averaged over the ten pairs of folds~\cite{Lange:2004:Stability, vonLuxburg:2010:Stability}. Since the users are the same in all folds and the preference distributions of two folds share three of their four interaction slices, reproducibility measures whether a structure survives the replacement of a quarter of the interactions of each user. \textit{Stability} is the preservation of the group through the pipeline defined above. A structure is useful for monitoring only if it is both non-trivial and reproducible; stability alone is not evidence of structural understanding.

\section{Methodology}
\label{sec:setup}

We employ three recommender algorithms: SVD, Bayesian Personalized Ranking (BPR)~\cite{Steffen:2012:BPR}, and Alternating Least Squares (ALS)~\cite{Takacs:2011:ALS}. They are among the most used in calibrated recommendation~\cite{Silva:2025:Survey}, and BPR and ALS follow~\cite{Silva:2025:Timeaware}. The source code, the environment files of every step, and the scripts that produce the tables and figures of this paper are available at \url{https://github.com/DiegoCorrea/Clustering\_Calibration}.

\subsection{Datasets}

We adopted three datasets from the movie domain: MovieLens 1M~\cite{Harper:2015:Movielens}, Yahoo Movies\footnote{https://webscope.sandbox.yahoo.com/catalog.php?datatype=r\&did=4}, and Twitter Movies\footnote{https://www.kaggle.com/datasets/tunguz/movietweetings}. Table~\ref{tab:datasets} presents their sizes before and after pre-processing; the dimensionality $|G|$ is the number of genres. The datasets use different rating scales. MovieLens 1M has integer ratings from 1 to 5. Yahoo Movies provides each rating both as a grade on a 13-level scale and as a rating on a 1--5 scale converted by the dataset provider (grades 1, 2--4, 5--7, 8--10, and 11--13 become 1, 2, 3, 4, and 5); we use the converted rating. Twitter Movies has integer ratings from 0 to 10. No further rescaling is applied, and a rating is considered relevant if it is at least 4 across all datasets, which corresponds to a grade of at least 8 out of 13 on Yahoo Movies. This threshold was not adapted to the ten-point scale of Twitter Movies and is lenient there: 96.6\% of its interactions are relevant, against 57.7\% on MovieLens and 84.3\% on Yahoo Movies (Section~\ref{sec:limitations}).

We remove the items without genre information, the users with at most 30 relevant interactions, and the items with at most 5 interactions (at most 4 on Yahoo Movies), and apply the user filter again; after the filters, every user has at least 31 relevant interactions (a few items end with 3 or 4 interactions after the last user filter). Finally, the feedback is binarized: relevant ratings become $w_{u,i}=1$ and the others $w_{u,i}=0$, and the original ratings are not used afterwards.

\begin{table}[th!]
    \centering
    \caption{Datasets before and after the pre-processing step.}
    \label{tab:datasets}
    \begin{tabular}{lcccc}
        \hline
        \textbf{Datasets}                 & $|U|$     & $|I|$  & $|W|$   & $|G|$ \\ \hline
        Original ML1M                     & 6040      & 3883   & 1000209 & 18  \\
        \textbf{Cleaned ML1M}             & 4323      & 3366   & 938581  & 18  \\
        Original Yahoo Movies             & 7642      & 62423  & 221367  & 20  \\
        \textbf{Cleaned Yahoo Movies}     & 404       & 1454   & 33992   & 19  \\
        Original Twitter Movies           & 70783     & 37342  & 906831  & 29  \\
        \textbf{Cleaned Twitter Movies}   & 5852      & 9488   & 569487  & 24  \\\hline
    \end{tabular}
\end{table}

Each user's interactions are shuffled and split into five slices. In fold $f$, slice $f$ is the test set, the next slice is the validation set, and the remaining three slices are the training set (60/20/20). The preference distribution of fold $f$ is computed from the training and validation interactions. All results are summarized over the five folds by their mean, dispersion, and statistical tests (Section~\ref{sec:statistics}).

\subsection{Recommendation and Calibration}
\label{sec:hyperparameters}
The hyperparameters of the recommender algorithms were selected by random search: 50 configurations were sampled from a search space of more than 100 and trained on the training sets and evaluated on the validation sets of the cross-validation; the best-performing one was selected. 

For each user, the candidate set consists of the 100 items with the highest predicted scores among the items the user has not interacted with. The recommenders are trained on the binarized feedback, and each candidate keeps its predicted score, without rescaling, as the weight $w_{r(i)}$ of Equations~\ref{eq:weighted_distribution_q} and~\ref{eq:dcg}, in the candidate set and in every list. The SVD predictions are clipped by the library to $[0,1]$, the range of the binarized feedback; 12.5\%, 61.4\%, and 94.0\% of the SVD candidates reach the upper bound on MovieLens, Yahoo Movies, and Twitter Movies, so the SVD weights are close to uniform on Twitter Movies. The BPR and ALS scores are unbounded inner products, and all observed candidate scores were positive (from 0.007 to 5.8). Because each genre of Equation~\ref{eq:weighted_distribution_q} is normalized by its own denominator, $Q$ depends only on the relative scores of the user's items, not on the range of each recommender. The calibration step (Equation~\ref{eq:tradeoff}, Surrogate Submodular, $C_{emanon2}$, NDCG, $\alpha = 0.01$) selects the top-10 list from the candidates with 11 constant trade-off weights $\lambda \in \{0.0, 0.1, \dots, 1.0\}$, denoted C@0.0 to C@1.0. The candidates are given to the selector in decreasing order of predicted score; in every fold, C@0.0 contains the ten highest-scored candidates of each user, in the same order.

\subsection{Selection of the Labeling Models}
\label{sec:model_selection}
There is no ground truth for the user groups, so the configuration of each labeling model is selected based on the preference distributions using an internal criterion: the mean signed Silhouette coefficient across the five folds. Each configuration is fitted to the PREF matrix for each fold. A configuration is eligible if it produces at least two groups in every fold and, for the density models, if at most 50\% of the users are noise; ties are broken in favor of fewer groups. If no configuration is eligible, the model is reported as such and is not evaluated on that dataset. The search space is as follows.
\begin{itemize}
    \item \textbf{Number of groups} $k$ (K-Means, BKM, Agglomerative, Spectral, Birch, FCM, GM, BGM): all values in $\{2,\dots,10\}$, $\{12, 14, \dots, 20\}$, $\{25, 30, \dots, 50\}$, and $\{60, 70, \dots, 100\}$ (25 values). The grid is denser for small $k$, where the Silhouette varies the most. For Birch and FCM, $k$ is the requested number of groups, and the number of non-empty groups can be smaller; for BGM, $k$ is an upper bound on the number of components.
    \item \textbf{Density models}: $\varepsilon \in \{0.05, 0.10, \dots, 0.55\}$ (DBSCAN only; OPTICS extracts the groups with the $\xi$ method), minimum number of samples $m \in \{2, 3, 5, 10, 15, 20, 30, 50, 75, 100\}$, and distance $\in$ \{Euclidean, Manhattan, Chebyshev, cosine, Bray-Curtis, Canberra, correlation\}; 50 configurations are sampled from the grid with a fixed seed.
    \item \textbf{Outlier detectors}: no search. All detectors flag 10\% of the users on PREF (contamination $c=0.1$ for IF, LOF and EE; $\nu=0.1$ for OCSVM and OCSVM-SGD), with IF using 100 trees and LOF using 20 neighbors and the Euclidean distance. A search on the Silhouette of a typical/atypical split would select the share of atypical users that best separates two blocks of users, which is not the purpose of a detector.
\end{itemize}
All stochastic models use a fixed random seed. The full search trace (every configuration and its Silhouette in each fold) is included in the published results.

\subsection{Statistical Analysis}
\label{sec:statistics}
For each dataset, recommender, labeling model, and stage, every measure is computed across all five folds. We report the mean and the half-width of the 95\% $t$-confidence interval over the folds. Because the training sets across folds overlap, the folds are not independent samples, and the intervals and $p$-values below are approximate~\cite{Nadeau:2003:Inference}; we therefore base our conclusions on the direction and magnitude of the effects and on consistency across datasets and recommenders, rather than on single tests.
\begin{itemize}
    \item \textbf{Stage contrasts}: paired $t$-tests over the folds between consecutive stages (PREF$\rightarrow$CAND, CAND$\rightarrow$C@0.0, C@0.0$\rightarrow$C@0.1, C@0.1$\rightarrow$C@1.0), with the Holm correction~\cite{Holm:1979:Sequentially} over the 15 labeling models of each dataset, recommender, contrast, and measure.
    \item \textbf{Equivalence}: a non-significant difference is not evidence of no difference. To claim that two stages are equivalent, we use the paired two one-sided tests (TOST)~\cite{Schuirmann:1987:TOST} with margin $\delta=0.05$ in ARI or Silhouette, i.e., 2.5\% of the range of these measures.
    \item \textbf{Effect of $\lambda$}: the Friedman test over $\lambda \in \{0.1, \dots, 1.0\}$ (blocks: folds), with the Holm correction over the models, and the TOST between C@0.1 and C@1.0.
    \item \textbf{Comparison of models}: the Friedman test over the models evaluated on all datasets, with the nine dataset $\times$ recommender combinations as blocks, followed by the Nemenyi critical difference~\cite{Demsar:2006:Statistical}.
\end{itemize}
All tests use $\alpha=0.05$.

\subsection{Scalability Benchmark}
\label{sec:scalability_setup}
To assess the cost of the protocol beyond the sizes of the datasets, we resample the preference distributions of Twitter Movies to $|U| \in \{1, 2, 4, 8, 16, 32, 64\}$ thousand users (bootstrap of the users plus a Gaussian jitter of standard deviation 0.01 on the non-zero values, so that resampled users are not duplicates), and widen the genre space to $|G| \in \{24, 96, 384\}$ by appending permuted and jittered copies of the genre columns. For each size, each model is fitted with the configuration selected for Twitter Movies, and the same number of users is projected onto it; we measure the wall-clock time on a single CPU thread. A model is not run on a larger size when its expected runtime exceeds 15 minutes, and Agglomerative and Spectral are limited to 16 thousand users because they store dense $|U|\times|U|$ matrices.

\section{Experimental Results}
\label{sec:final_results}
We first verify that the post-processing calibrates the lists, because the interpretation of the structural results depends on it. We then answer the research questions, compare the labeling models, and report the protocol's cost. Unless stated otherwise, values are means over the five folds, intervals are 95\% confidence intervals over the folds, and ``significant'' refers to the Holm-corrected tests of Section~\ref{sec:statistics}. Because the folds share interactions, these intervals and tests are approximate.

\subsection{Manipulation Check: Does the Post-processing Calibrate?}
\label{sec:manipulation}
Table~\ref{tab:calibration_check} and Fig.~\ref{fig:calibration_check} compare each stage with the genre preference distribution. The uncalibrated top-10 lists (C@0.0) are strongly miscalibrated (KL between 1.20 and 2.24) and cover few genres (6.5 to 13.6 per user). With $\lambda=0.1$, the KL drops to between 0.11 and 0.61 in all nine dataset $\times$ recommender combinations, below the KL of the 100 candidates themselves, and the lists cover 12.7 to 17.4 genres per user. Hence, the calibration step does what it is designed to do.

From $\lambda=0.1$ to 1.0, the miscalibration does not change (the differences between C@0.1 and C@1.0 are below 0.003), but part of the items does. The overlap of both lists with C@0.0 is low (Jaccard similarity of 0.01--0.07 at $\lambda=0.1$ and 0.07--0.11 at $\lambda=1.0$) and does not show whether the calibrated lists are similar to each other, so we also compare them directly. The Jaccard similarity between the items of C@0.1 and C@1.0 is 0.39--0.55 with ALS and BPR and 0.57--0.99 with SVD (Table~\ref{tab:calibration_check}), and it decreases steadily as $\lambda$ grows; the same ten items are recommended at both weights to only 1\%--10\% of the users, except with SVD on Yahoo Movies (61\%) and Twitter Movies (95\%). What is preserved is the genre composition: for at least 99.8\% of the users, C@0.1 and C@1.0 contain the same genres, and the change of a user's genre distribution between the two weights is on average 0.2\%--27\% of the mean distance between two users at C@0.1. The reason is the scale of $C_{emanon2}$: for a genre of the user that is missing from the list, $\tilde{Q}(g|u)=\alpha P(g|u)$ and the term of Equation~\ref{eq:vicisSymmetricChiSquareEmanon2} equals $((1-\alpha)/\alpha)^2 = 9{,}801$, whereas $S_{ndcg}\le 1$. The objective is therefore dominated by the number of the user's genres absent from the list (its median at C@0.1 is about $10^4$, i.e., about one missing genre), and any $\lambda \geq 0.1$ makes genre coverage a lexicographic priority; $\lambda$ only breaks ties among lists that cover the same genres, which is why it changes the items but not the genres. This saturation has a cost in relevance: with ALS and BPR, the MAP@10 on the test interactions falls by a factor of 2 to 10 from C@0.0 to C@0.1 (e.g., ALS on MovieLens, from 0.252 to 0.063). Part of this cost comes from the relevance term itself, which rewards lists in decreasing order of score rather than high scores (Section~\ref{sec:related}). With ALS and BPR, almost no calibrated list (at most 0.1\% of the users) is in decreasing order of score, and the mean rank of the selected items among the 100 candidates is 56--65 at $\lambda=0.1$, worse than a random choice (50.5), and 41--47 at $\lambda=1.0$, where the relevance term is absent and ties are broken by predicted score; this is also why the MAP@10 of ALS and BPR increases slightly (by at most 0.02) from C@0.1 to C@1.0. SVD has a very low MAP@10 already at C@0.0 (at most 0.020) and is not affected. The flat behavior over $\lambda$ reported below concerns the miscalibration and the structural measures, not the items, and must be read in this light: it is a property of this trade-off and divergence over $0.1\le\lambda\le1.0$, not evidence that the calibration weight is structurally irrelevant in general.

\begin{table}[!t]
\centering
\caption{Manipulation check of the calibration. Item overlap: Jaccard similarity between the items of C@0.0 and C@0.1 (0.0/0.1) and between the items of the calibrated lists C@0.1 and C@1.0 (0.1/1.0). MAP: MAP@10 on the test interactions. Means over the five folds only, without intervals.}
\label{tab:calibration_check}
\scriptsize
\setlength{\tabcolsep}{2.5pt}
\begin{tabular}{lrrrrrrrr}
\toprule
 & \multicolumn{4}{c}{KL} & \multicolumn{2}{c}{Item overlap} & \multicolumn{2}{c}{MAP} \\
\cmidrule(lr){2-5} \cmidrule(lr){6-7} \cmidrule(lr){8-9}
Rec. & CAND & C@0.0 & C@0.1 & C@1.0 & 0.0/0.1 & 0.1/1.0 & C@0.0 & C@0.1 \\
\midrule
\multicolumn{9}{l}{\textit{Yahoo Movies}} \\
BPR & 0.278 & 1.364 & 0.189 & 0.187 & 0.01 & 0.42 & 0.153 & 0.015 \\
ALS & 0.241 & 1.224 & 0.137 & 0.136 & 0.02 & 0.39 & 0.174 & 0.021 \\
SVD & 0.277 & 1.197 & 0.111 & 0.111 & 0.06 & 0.84 & 0.006 & 0.011 \\
\midrule
\multicolumn{9}{l}{\textit{MovieLens-1M}} \\
BPR & 0.677 & 2.238 & 0.614 & 0.613 & 0.02 & 0.44 & 0.120 & 0.052 \\
ALS & 0.314 & 1.564 & 0.212 & 0.210 & 0.03 & 0.48 & 0.252 & 0.063 \\
SVD & 0.464 & 1.759 & 0.280 & 0.279 & 0.03 & 0.57 & 0.020 & 0.040 \\
\midrule
\multicolumn{9}{l}{\textit{Twitter Movies}} \\
BPR & 0.356 & 1.591 & 0.220 & 0.219 & 0.02 & 0.55 & 0.037 & 0.013 \\
ALS & 0.345 & 1.551 & 0.248 & 0.247 & 0.02 & 0.47 & 0.105 & 0.022 \\
SVD & 0.321 & 1.324 & 0.123 & 0.123 & 0.07 & 0.99 & 0.001 & 0.001 \\
\bottomrule
\end{tabular}
\end{table}

\begin{figure*}[!t]
    \centering
    \includegraphics[width=\linewidth]{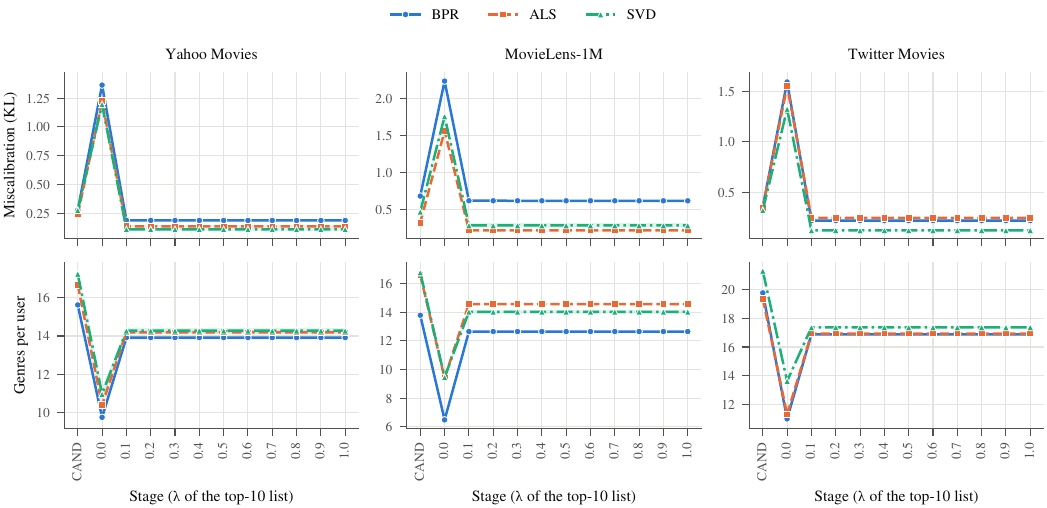}
    \caption{Manipulation check. Top: miscalibration (KL) between the genre preference distribution and each stage; bottom: number of genres present in the distribution of each user. Lines are means over the five folds and bands are approximate 95\% confidence intervals (Section~\ref{sec:statistics}).}
    \label{fig:calibration_check}
\end{figure*}

\subsection{RQ1: How Many Groups Do the Preference Distributions Contain?}
\label{sec:rq1}
Fig.~\ref{fig:search} shows the mean Silhouette of the partition and mixture models for every evaluated number of groups.

\textit{The preference distributions have a weak and coarse structure.} The Silhouette decreases with $k$ for almost all models (Fig.~\ref{fig:search}), and the search selects two groups for all partition and mixture models on MovieLens and Twitter Movies (three for the Gaussian mixtures on MovieLens), and two to four groups on Yahoo Movies, with the exception of Agglomerative clustering, whose Silhouette increases slowly with $k$ up to 0.16 at $k=100$. The selected partitions reach Silhouette values of about 0.32 on MovieLens, 0.24--0.26 on Twitter Movies, and 0.13--0.16 on Yahoo Movies (0.26 for Birch, whose structure is near-trivial); following the usual reading of the coefficient~\cite{ROUSSEEUW:1987:JCAM}, this is at most a weak structure, and none on Yahoo Movies. There is no evidence of a large number of fine-grained, well-separated user groups.

\textit{Coarse partitions are reproducible; fine-grained ones are not.} K-Means, BKM, FCM, Spectral, and Agglomerative ($k=2$) produce almost the same partition in different folds of MovieLens and Twitter Movies (cross-fold ARI between 0.71 and 0.73), and K-Means, BKM, FCM, and Spectral produce a moderately reproducible one on the smaller Yahoo Movies (0.47--0.49). The fine-grained structures are not reproducible: Agglomerative with 100 groups (0.16) and OPTICS with 75 groups (0.14) on Yahoo Movies, and DBSCAN, which finds about 300 micro-groups and a negative Silhouette on Twitter Movies (0.32). The density models are, moreover, unstable across datasets: no OPTICS configuration was eligible on MovieLens and Twitter Movies (all left more than half of the users as noise or found fewer than two groups in some fold), and DBSCAN finds two groups with 36\% of noise on MovieLens but a near-trivial structure (98\% of the users in one group) on Yahoo Movies.

\textit{Outlier detectors do not describe groups.} By construction, they split the users into 90\% typical and 10\% atypical users (effective number of groups of 1.38). Which users are atypical is moderately reproducible (cross-fold ARI from 0.36 for LOF to 0.69 for OCSVM-SGD).

\textit{What do the groups separate?} Table~\ref{tab:interpretation} identifies the genre that separates the K-Means groups the most. On MovieLens and Twitter Movies, it is \textit{Documentary} that accounts for most of the spread of the centroids: one group contains users whose distribution has this genre (centroid close to 0.9 on MovieLens), and the other contains users without it (close to 0). Without this genre, the Silhouette drops to 0.19 and 0.13, i.e., no substantial structure remains. This is a consequence of the class-weighted strategy: since documentaries usually have a single genre, the value of the genre is either 0 or close to 1, whereas the genres of multi-genre items are compressed between 0.2 and 0.5, so the presence of a rare single-genre category dominates the Euclidean geometry. Users with the genre also have longer profiles (244 versus 123 interactions on MovieLens, 113 versus 60 on Twitter Movies), so the coarse structure reflects the breadth of profiles rather than a typology of tastes. On Yahoo Movies, the most separating genre (Western) accounts for 40\% of the spread, and the Silhouette does not change without it (0.15), so its weak structure is not explained by a single genre.

\textbf{Answer to RQ1.} The genre-based preference distributions contain a weak and coarse structure: the partition and mixture models find two to four groups (with the single exception of Agglomerative clustering on Yahoo Movies), with Silhouette values of at most 0.32; DBSCAN reaches 0.41 on MovieLens only by leaving 36\% of the users as noise. On the two larger datasets, this structure is reproducible for the partition models, and it is dominated by the presence of rare single-genre categories, which the class-weighted strategy emphasizes; fine-grained structures with tens of groups are neither cohesive nor reproducible.

\begin{figure*}[!t]
    \centering
    \includegraphics[width=\linewidth]{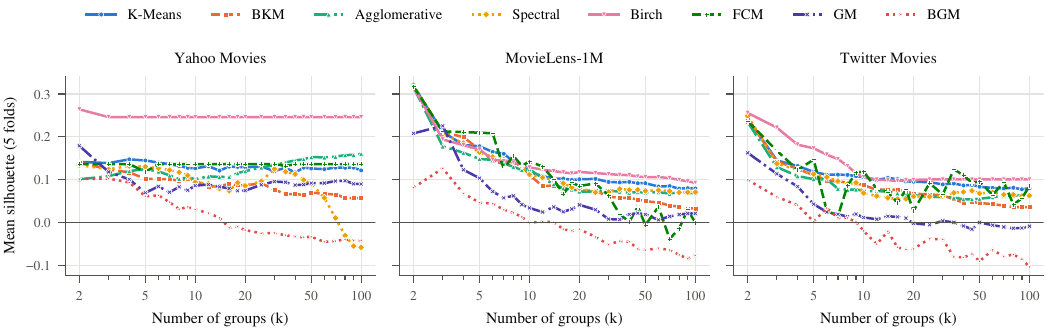}
    \caption{Mean Silhouette over the five folds of the preference distributions for every number of groups evaluated in the search (partition and mixture models).}
    \label{fig:search}
\end{figure*}

\begin{table*}[!t]
\centering
\caption{Interpretation of the K-Means groups. Genre: the genre with the largest spread of the group centroids (Spread: its share of the total spread); SC: Silhouette with all genres and without that genre (same $k$); Users with the genre: share of users whose distribution contains the genre at each stage (mean over folds and recommenders). Means over the five folds only, without intervals.}
\label{tab:interpretation}
\footnotesize
\setlength{\tabcolsep}{5pt}
\begin{tabular}{llrrrrrrrr}
\toprule
 & & & \multicolumn{2}{c}{SC} & \multicolumn{5}{c}{Users with the genre} \\
\cmidrule(lr){4-5} \cmidrule(lr){6-10}
Dataset & Genre & Spread & All & W/o & PREF & CAND & C@0.0 & C@0.1 & C@1.0 \\
\midrule
Yahoo Movies & Western & 0.40 & 0.15 & 0.15 & 0.58 & 0.92 & 0.17 & 0.49 & 0.49 \\
MovieLens-1M & Documentary & 0.91 & 0.32 & 0.19 & 0.42 & 0.56 & 0.05 & 0.23 & 0.23 \\
Twitter Movies & Documentary & 0.94 & 0.24 & 0.13 & 0.33 & 0.60 & 0.22 & 0.21 & 0.21 \\
\bottomrule
\end{tabular}
\end{table*}

\subsection{RQ2: Do Users Keep Their Preference Group Along the Pipeline?}
\label{sec:rq2}
Table~\ref{tab:stage_ari} reports the ARI between the reference groups and the groups of each later stage, and Fig.~\ref{fig:stage_ari} shows its evolution for each family of models.

\textit{Candidate generation erases the group membership.} At the candidate stage, the ARI is between $-0.01$ and 0.11 for all models, datasets, and recommenders, i.e., at the level expected by chance; the decrease from PREF is significant in all 129 (model, recommender, dataset) cases (Table~\ref{tab:contrasts}). On average, more users are assigned to one reference group: the share of the largest group increases (e.g., from 0.67 to 0.78 on MovieLens and from 0.69 to 0.90 on Twitter Movies for the partition models). The presence of the genre that defines the groups no longer reflects the preferences (Table~\ref{tab:interpretation}): with SVD, it is present in the candidates of 99\% of the users on all datasets, against 42\% (MovieLens), 34\% (Twitter Movies), and 58\% (Yahoo Movies) in the preferences, whereas with ALS on Twitter Movies, it is present in the candidates of only 4\% of the users. These assignment changes do not by themselves show that the users become closer to each other. The mean Euclidean distance between the users' distributions, a direct measure of dispersion, decreases at the candidate stage in eight of the nine dataset $\times$ recommender combinations (to 55\%--95\% of its value at PREF), but increases with BPR on MovieLens (to 117\%--118\% in all folds), where the ARI is also at chance level. The candidate distributions are therefore usually less dispersed than the preferences, but the loss of group membership does not require it; it is consistent with the change in the presence of the defining genre described above.

\textit{The uncalibrated top-10 list does not recover it.} At C@0.0, the ARI remains between $-0.04$ and 0.06 and Cohen's $\kappa$ is close to zero. For the coarse partition models, 35\% to 66\% of users are in their preference group, which is what group sizes alone would produce by chance ($\kappa \le 0.06$). The share of users whose lists contain the dominant genre now falls to 0.5\%--10\% on MovieLens (compared with 42\% in the preferences), and the outlier detectors flag between 43\% and 90\% of users as atypical: the distributions of short, uncalibrated lists lie outside the region of the preference distributions.

\textit{Calibration restores a large part of the group membership, depending on the recommender.} From C@0.0 to C@0.1, the ARI increases significantly in 110 of the 129 cases, by 0.37 to 0.39 on average. For the coarse-partition models, 80\% to 87\% of users return to their preference group on average ($\kappa$ between 0.59 and 0.72, ARI between 0.53 and 0.56). The recovery depends strongly on the recommender that produced the candidates: the ARI of the partition models after calibration is 0.62--0.94 with SVD (94\%--98\% of the users return to their group), 0.42--0.65 with BPR (84\%--92\%), and 0.03--0.45 with ALS (70\%--87\%), with almost no recovery for ALS on Twitter Movies. The dominant genre explains the difference: after calibration, the share of users with the genre is close to the preference level when the candidates contain it (SVD: 34\% on MovieLens and 33\% on Twitter Movies, against 42\% and 34\%), but not when they do not (ALS on Twitter Movies: 2\%, against 34\%). Calibration can only select from the candidates, so the structure it can restore is bounded by what candidate generation preserved. The recovery is weaker for the mixture models (ARI 0.32--0.45), the density models (0.09--0.35), and most outlier detectors (0.23--0.31 on average), with the Elliptic Envelope as an exception (0.45--0.70). Restoring the membership is the expected effect of a method whose target is the preference distribution; group preservation gives a direct, interpretable view of this effect.

\textit{The comparison of the first version was not informative.} Fig.~\ref{fig:independent} contrasts the measure used in the first version of this study (an independent model fitted on each stage and the Jaccard score of the raw labels) with the ARI of the same two labelings. The raw-label Jaccard is high for the outlier detectors even when their agreement is at chance level (mean 0.51 against a mean ARI of 0.15), because both labelings assign the same label value to the majority of typical users; conversely, partition models with nearly identical groups can obtain a raw-label Jaccard close to zero when the group numbers are permuted. The rank correlation between the two measures is only 0.44.

\begin{table*}[!t]
\centering
\caption{Group preservation between PREF and each later stage: ARI (chance-corrected; 0 is the agreement expected by chance). The users of every stage are projected onto the groups fitted on PREF, so all stages share the group identities. C@1.0 is equivalent to C@0.1 (Table~\ref{tab:flatness}). Values are means over the three recommenders $\pm$ half-width of the 95\% confidence interval over the five folds, approximate because the folds share interactions (Section~\ref{sec:statistics}); --: no eligible configuration.}
\label{tab:stage_ari}
\scriptsize
\setlength{\tabcolsep}{3pt}
\begin{tabular}{lrrrrrrrrr}
\toprule
 & \multicolumn{3}{c}{Yahoo Movies} & \multicolumn{3}{c}{MovieLens-1M} & \multicolumn{3}{c}{Twitter Movies} \\
\cmidrule(lr){2-4} \cmidrule(lr){5-7} \cmidrule(lr){8-10}
Model & CAND & C@0.0 & C@0.1 & CAND & C@0.0 & C@0.1 & CAND & C@0.0 & C@0.1 \\
\midrule
K-Means & 0.02$\pm$0.01 & 0.01$\pm$0.01 & 0.64$\pm$0.03 & 0.08$\pm$0.00 & 0.02$\pm$0.00 & 0.56$\pm$0.01 & $-$0.01$\pm$0.00 & 0.03$\pm$0.00 & 0.52$\pm$0.01 \\
BKM & $-$0.00$\pm$0.00 & $-$0.00$\pm$0.00 & 0.68$\pm$0.08 & 0.08$\pm$0.00 & 0.02$\pm$0.00 & 0.56$\pm$0.01 & $-$0.01$\pm$0.00 & 0.03$\pm$0.00 & 0.52$\pm$0.01 \\
Agglomerative & 0.02$\pm$0.01 & 0.01$\pm$0.01 & 0.29$\pm$0.03 & 0.08$\pm$0.00 & 0.02$\pm$0.00 & 0.57$\pm$0.01 & $-$0.01$\pm$0.00 & 0.03$\pm$0.00 & 0.54$\pm$0.01 \\
Spectral & $-$0.00$\pm$0.00 & $-$0.00$\pm$0.00 & 0.58$\pm$0.05 & 0.08$\pm$0.01 & 0.02$\pm$0.00 & 0.55$\pm$0.01 & $-$0.01$\pm$0.00 & 0.03$\pm$0.01 & 0.48$\pm$0.01 \\
Birch & 0.02$\pm$0.05 & 0.01$\pm$0.04 & 0.21$\pm$0.37 & 0.07$\pm$0.00 & 0.02$\pm$0.00 & 0.60$\pm$0.01 & 0.00$\pm$0.01 & 0.01$\pm$0.02 & 0.32$\pm$0.30 \\
FCM & 0.00$\pm$0.00 & 0.00$\pm$0.00 & 0.59$\pm$0.02 & 0.07$\pm$0.00 & 0.02$\pm$0.00 & 0.58$\pm$0.01 & $-$0.00$\pm$0.00 & 0.03$\pm$0.00 & 0.59$\pm$0.01 \\
\midrule
GM & 0.01$\pm$0.06 & 0.01$\pm$0.03 & 0.31$\pm$0.36 & 0.06$\pm$0.01 & $-$0.01$\pm$0.01 & 0.41$\pm$0.01 & 0.02$\pm$0.03 & 0.03$\pm$0.00 & 0.46$\pm$0.14 \\
BGM & 0.07$\pm$0.05 & 0.06$\pm$0.04 & 0.50$\pm$0.25 & 0.02$\pm$0.01 & $-$0.00$\pm$0.01 & 0.24$\pm$0.10 & 0.03$\pm$0.02 & 0.01$\pm$0.03 & 0.45$\pm$0.13 \\
\midrule
DBSCAN & $-$0.01$\pm$0.01 & $-$0.02$\pm$0.01 & 0.01$\pm$0.03 & 0.02$\pm$0.00 & 0.00$\pm$0.00 & 0.19$\pm$0.01 & 0.01$\pm$0.00 & 0.00$\pm$0.00 & 0.35$\pm$0.02 \\
OPTICS & $-$0.00$\pm$0.01 & $-$0.00$\pm$0.01 & 0.18$\pm$0.03 & -- & -- & -- & -- & -- & -- \\
\midrule
IF & 0.02$\pm$0.02 & 0.00$\pm$0.01 & 0.33$\pm$0.09 & $-$0.00$\pm$0.00 & $-$0.02$\pm$0.01 & 0.23$\pm$0.04 & 0.05$\pm$0.01 & $-$0.02$\pm$0.00 & 0.32$\pm$0.04 \\
LOF & 0.01$\pm$0.02 & $-$0.00$\pm$0.00 & 0.22$\pm$0.09 & 0.02$\pm$0.01 & 0.01$\pm$0.01 & 0.09$\pm$0.02 & 0.02$\pm$0.01 & $-$0.00$\pm$0.00 & 0.16$\pm$0.01 \\
OCSVM & 0.01$\pm$0.02 & $-$0.01$\pm$0.01 & 0.24$\pm$0.03 & 0.00$\pm$0.00 & $-$0.01$\pm$0.01 & 0.20$\pm$0.01 & 0.03$\pm$0.01 & $-$0.02$\pm$0.01 & 0.29$\pm$0.01 \\
OCSVM-SGD & $-$0.00$\pm$0.00 & $-$0.02$\pm$0.01 & 0.05$\pm$0.02 & 0.11$\pm$0.01 & $-$0.04$\pm$0.01 & 0.16$\pm$0.03 & 0.04$\pm$0.01 & $-$0.01$\pm$0.01 & 0.02$\pm$0.01 \\
EE & 0.00$\pm$0.01 & $-$0.03$\pm$0.01 & 0.70$\pm$0.05 & 0.00$\pm$0.00 & $-$0.03$\pm$0.00 & 0.45$\pm$0.01 & 0.03$\pm$0.02 & $-$0.02$\pm$0.00 & 0.57$\pm$0.06 \\
\bottomrule
\end{tabular}
\end{table*}

\begin{figure*}[!t]
    \centering
    \includegraphics[width=\linewidth]{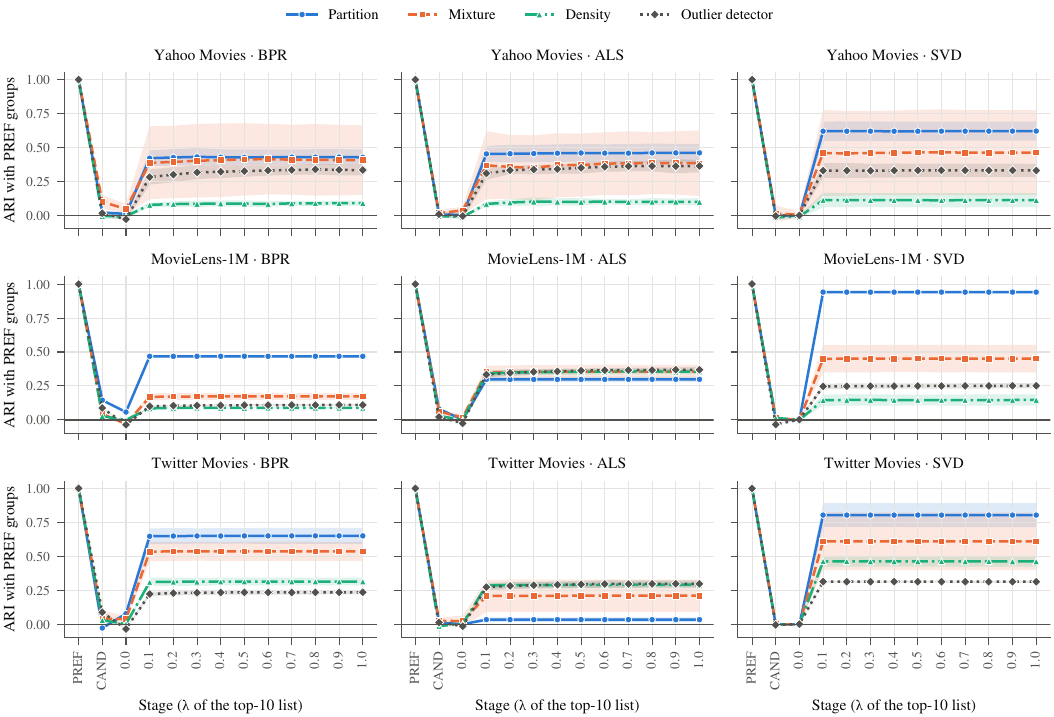}
    \caption{Group preservation (ARI between the reference groups and the groups of each stage) along the pipeline: PREF, candidate items (CAND), and the top-10 lists for each trade-off weight. Lines are means of the models of each family over the five folds; bands are approximate 95\% confidence intervals over the folds (Section~\ref{sec:statistics}). The horizontal line is the agreement expected by chance. The per-model curves are provided as supplementary material.}
    \label{fig:stage_ari}
\end{figure*}

\begin{figure}[!t]
    \centering
    \includegraphics[width=\linewidth]{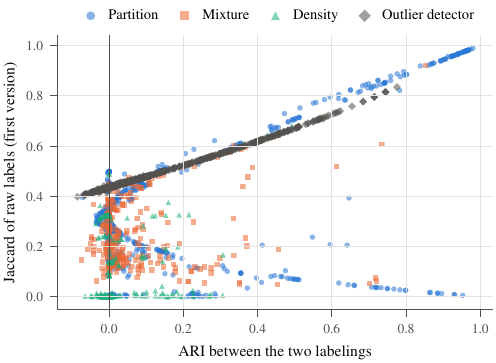}
    \caption{Measure of the first version (Jaccard score of the raw labels of independently fitted models) versus the ARI of the same two labelings, for CAND, C@0.0, and C@1.0 (each point: a dataset, recommender, model, fold, and stage).}
    \label{fig:independent}
\end{figure}

\subsection{RQ3: Where Does the Structure Change, and Does $\lambda$ Matter?}
\label{sec:rq3}
Table~\ref{tab:contrasts} summarizes the statistical evidence for the change between consecutive stages, and Fig.~\ref{fig:stage_silhouette} shows the cohesion of the reference groups at each stage.

\textit{Membership and cohesion behave differently.} The group membership is lost at candidate generation and restored by calibration (RQ2). The Silhouette does not follow the same pattern: from PREF to CAND it increases in 49 cases and decreases in only 20, while more users are assigned to the majority group and, in most combinations, the users' distributions become less dispersed (Section~\ref{sec:rq2}). It is the truncation to the top-10 list that reduces the cohesion (significant decrease in 75 of 129 cases, by 0.12 to 0.22 on average), and it also increases the dispersion: the mean distance between users is larger at C@0.0 than at CAND in all 45 (dataset, recommender, fold) cases, and larger than at PREF in seven of the nine combinations. Calibration increases the cohesion again (57 increases, 9 decreases) and brings the mean distance between users back to 79\%--105\% of its value at PREF, and the cohesion of the calibrated lists is equivalent to that of the preferences within $\pm0.05$ in 81 of 129 cases. A high Silhouette at a later stage, therefore, does not mean that users kept their groups; cohesion should be read together with a membership measure such as the ARI.

\textit{In the evaluated configuration, the structure does not change from $\lambda=0.1$ to 1.0.} The ARI and the Silhouette of C@0.1 and C@1.0 are equivalent within $\pm0.05$ in 116 and 123 of the 129 cases, respectively (Table~\ref{tab:flatness}). The Friedman test detects a dependence on $\lambda$ in only 15 cases for the ARI, almost all of them outlier detectors (OCSVM-SGD, IF, OCSVM) or DBSCAN, and the largest change over the whole range of $\lambda$ is 0.12 (median 0.001--0.013). This is consistent with the manipulation check (Section~\ref{sec:manipulation}).

\textbf{Answer to RQ3.} Group membership is lost at candidate generation and is not recovered by the uncalibrated top-10 list; cohesion is lost mainly when the candidates are truncated to the top-10 list; calibration restores a large part of both, to an extent that depends on the recommender. In the evaluated setting, values of $\lambda$ from 0.1 to 1.0 do not change the structure: they replace some of the recommended items but keep the genres of the lists and their miscalibration.

\begin{table}[!t]
\centering
\caption{Statistical evidence for the change between consecutive stages, over the 45 (model, recommender) cases of each dataset. $\downarrow$/$\uparrow$: significant decrease/increase (paired $t$-test over the five folds, Holm correction over the 15 models, $\alpha=0.05$); $\approx$: equivalent within $\pm 0.05$ (paired TOST, $\alpha=0.05$). The remaining cases are inconclusive. The tests are approximate because the folds share interactions (Section~\ref{sec:statistics}).}
\label{tab:contrasts}
\footnotesize
\setlength{\tabcolsep}{3pt}
\begin{tabular}{llrrrrrr}
\toprule
 & & \multicolumn{3}{c}{Silhouette} & \multicolumn{3}{c}{ARI} \\
\cmidrule(lr){3-5} \cmidrule(lr){6-8}
Dataset & Contrast & $\downarrow$ & $\uparrow$ & $\approx$ & $\downarrow$ & $\uparrow$ & $\approx$ \\
\midrule
Yahoo Movies & PREF$\rightarrow$CAND & 0 & 11 & 1 & 45 & 0 & 0 \\
 & CAND$\rightarrow$C@0.0 & 19 & 0 & 0 & 0 & 0 & 35 \\
 & C@0.0$\rightarrow$C@0.1 & 1 & 17 & 5 & 0 & 32 & 2 \\
 & C@0.1$\rightarrow$C@1.0 & 0 & 0 & 40 & 0 & 2 & 35 \\
\midrule
MovieLens-1M & PREF$\rightarrow$CAND & 17 & 18 & 6 & 42 & 0 & 0 \\
 & CAND$\rightarrow$C@0.0 & 31 & 1 & 8 & 30 & 4 & 17 \\
 & C@0.0$\rightarrow$C@0.1 & 2 & 20 & 14 & 0 & 42 & 0 \\
 & C@0.1$\rightarrow$C@1.0 & 1 & 0 & 42 & 0 & 7 & 40 \\
\midrule
Twitter Movies & PREF$\rightarrow$CAND & 3 & 20 & 13 & 42 & 0 & 0 \\
 & CAND$\rightarrow$C@0.0 & 25 & 2 & 6 & 15 & 6 & 28 \\
 & C@0.0$\rightarrow$C@0.1 & 6 & 20 & 13 & 0 & 36 & 3 \\
 & C@0.1$\rightarrow$C@1.0 & 1 & 0 & 41 & 0 & 3 & 41 \\
\bottomrule
\end{tabular}
\end{table}

\begin{table}[!t]
\centering
\caption{Does the structure change with the trade-off weight beyond $\lambda=0.1$? For each of the 45 (model, recommender) cases: Var.: the Friedman test over $\lambda\in\{0.1,\dots,1.0\}$ (blocks: folds; Holm correction over the models) rejects constancy; Eq.: C@0.1 and C@1.0 are equivalent within $\pm 0.05$ (paired TOST); Range: largest difference between the fold means of two values of $\lambda$ (median over the cases). The tests are approximate because the folds share interactions (Section~\ref{sec:statistics}).}
\label{tab:flatness}
\footnotesize
\setlength{\tabcolsep}{4pt}
\begin{tabular}{lrrrrrr}
\toprule
 & \multicolumn{3}{c}{Silhouette} & \multicolumn{3}{c}{ARI} \\
\cmidrule(lr){2-4} \cmidrule(lr){5-7}
Dataset & Var. & Eq. & Range & Var. & Eq. & Range \\
\midrule
Yahoo Movies & 4 & 40 & 0.005 & 2 & 35 & 0.013 \\
MovieLens-1M & 18 & 42 & 0.002 & 8 & 40 & 0.002 \\
Twitter Movies & 2 & 41 & 0.001 & 5 & 41 & 0.001 \\
\bottomrule
\end{tabular}
\end{table}

\begin{figure*}[!t]
    \centering
    \includegraphics[width=\linewidth]{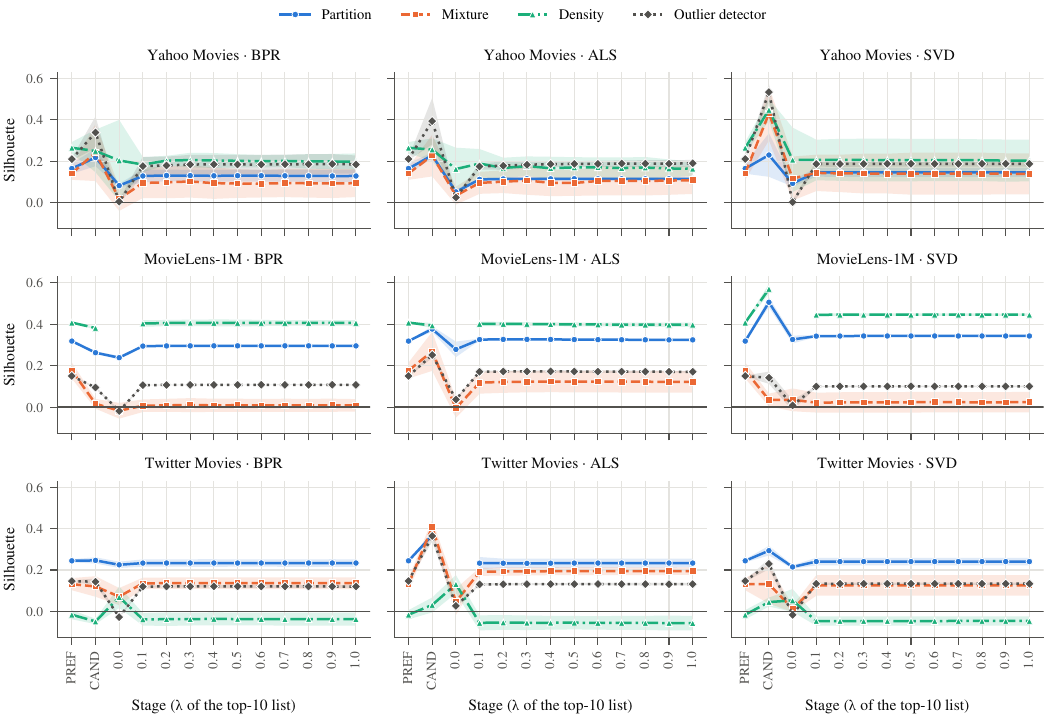}
    \caption{Cohesion (signed Silhouette) of the reference groups at each stage. Lines are means of the models of each family over the five folds; bands are approximate 95\% confidence intervals over the folds (Section~\ref{sec:statistics}).}
    \label{fig:stage_silhouette}
\end{figure*}

\subsection{Which Labeling Models Describe and Which Preserve the Structure?}
\label{sec:model_comparison}
Table~\ref{tab:ranking} ranks the models over the nine dataset $\times$ recommender combinations. The Friedman tests reject the equality of the models for every stage and measure ($p \le 0.043$), but the Nemenyi critical difference is large with 14 models and nine blocks (6.6 ranks), so only large differences are significant. OPTICS is not ranked because it was not evaluated on two datasets. After calibration, FCM, the Elliptic Envelope, BKM, and K-Means have the best average ranks for the ARI, and OCSVM-SGD, LOF, and DBSCAN the worst. The B$^3$ column shows why our conclusions rely on the chance-corrected measures: its best ranks go to IF, OCSVM-SGD, Birch, and EE, whose largest group holds 90\% of the users (81\%--89\% for Birch on Yahoo Movies and Twitter Movies), a group size for which even independent labelings reach a B-cubed F1 of about 0.82 (Section~\ref{sec:protocol}).

Fig.~\ref{fig:description_stability} separates descriptive quality from stability. The coarse partition models (K-Means, BKM, FCM, Spectral) are in the upper-right region on MovieLens and Twitter Movies: their groups are non-trivial ($N_{\mathrm{eff}} \approx 1.9$), reproducible across folds (0.71--0.73), and preserved after calibration (ARI 0.48--0.59). The Elliptic Envelope is as stable, but its structure is a 90/10 split by design: it monitors which users are atypical (the Jaccard of the atypical users at PREF and C@1.0 is 0.44--0.64, against 0.05--0.07 expected by chance), not which groups exist. Reproducibility alone is not sufficient either: DBSCAN on Yahoo Movies is the most reproducible model (0.74) because its structure is trivial, and it is not preserved at all (ARI 0.01). Hence, the first version's claim that outlier-detection models provide the best structural understanding is not supported: stability and structural understanding are distinct properties, and only the coarse-partition models exhibited both.

\begin{table}[!t]
\centering
\caption{Average rank of the labeling models (1 = highest value) over the 9 dataset $\times$ recommender blocks. Friedman tests: ARI CAND: $p=0.03$, ARI C@0.0: $p=0.013$, ARI C@1.0: $p<0.001$, B$^3$ C@0.0: $p<0.001$, SC C@0.0: $p<0.001$. Not ranked (OPTICS): no eligible configuration in some dataset, and the Friedman test requires complete blocks. Bold: ranks within the Nemenyi critical difference (CD $=6.61$) of the best model of the column. Ranks are computed from the fold means, without intervals. B$^3$ (B-cubed F1) is not corrected for chance and is high for labelings with a dominant group (Section~\ref{sec:protocol}).}
\label{tab:ranking}
\footnotesize
\setlength{\tabcolsep}{4pt}
\begin{tabular}{lrrrrr}
\toprule
 & \multicolumn{3}{c}{ARI} & B$^3$ & SC \\
\cmidrule(lr){2-4} \cmidrule(lr){5-5} \cmidrule(lr){6-6}
Model & CAND & C@0.0 & C@1.0 & C@0.0 & C@0.0 \\
\midrule
K-Means & \textbf{6.7} & \textbf{6.5} & \textbf{5.0} & \textbf{9.4} & \textbf{4.6} \\
BKM & \textbf{7.8} & \textbf{6.5} & \textbf{4.8} & \textbf{8.3} & \textbf{4.3} \\
Agglomerative & \textbf{6.1} & \textbf{5.9} & \textbf{6.4} & 10.7 & \textbf{7.9} \\
Spectral & \textbf{7.4} & \textbf{7.3} & \textbf{6.6} & \textbf{6.8} & \textbf{3.4} \\
Birch & \textbf{6.4} & \textbf{7.1} & \textbf{8.1} & \textbf{5.0} & \textbf{5.5} \\
FCM & \textbf{7.2} & \textbf{6.7} & \textbf{4.2} & \textbf{10.3} & \textbf{5.1} \\
\midrule
GM & \textbf{4.6} & \textbf{5.4} & \textbf{6.6} & \textbf{7.7} & \textbf{7.3} \\
BGM & \textbf{4.7} & \textbf{6.2} & \textbf{6.4} & \textbf{9.7} & \textbf{9.2} \\
\midrule
DBSCAN & \textbf{11.0} & \textbf{8.8} & \textbf{10.6} & \textbf{9.4} & \textbf{9.9} \\
\midrule
IF & \textbf{8.2} & \textbf{7.7} & \textbf{8.0} & \textbf{3.8} & 12.2 \\
LOF & \textbf{8.9} & \textbf{5.7} & 11.8 & \textbf{8.4} & \textbf{8.0} \\
OCSVM & \textbf{9.6} & \textbf{9.0} & \textbf{9.8} & \textbf{5.9} & 11.2 \\
OCSVM-SGD & \textbf{6.4} & \textbf{9.2} & 12.3 & \textbf{4.2} & \textbf{6.0} \\
EE & \textbf{10.0} & 13.0 & \textbf{4.4} & \textbf{5.3} & 10.3 \\
\bottomrule
\end{tabular}
\end{table}

\begin{figure*}[!t]
    \centering
    \includegraphics[width=\linewidth]{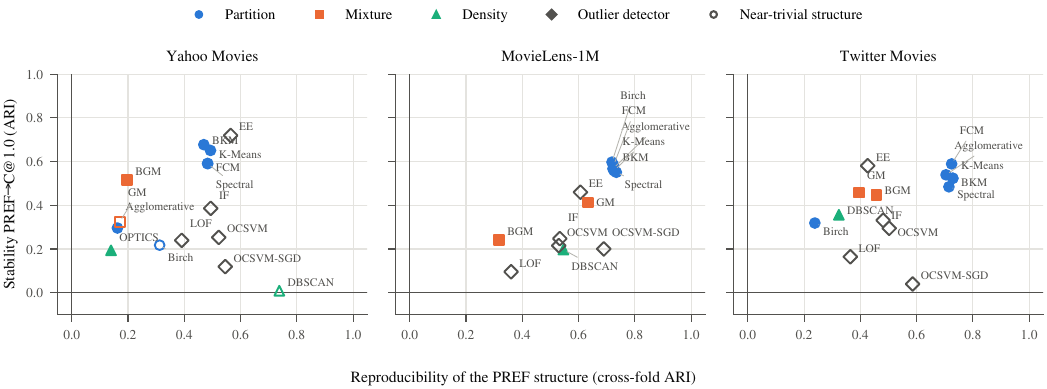}
    \caption{Descriptive quality versus stability. Horizontal axis: reproducibility of the PREF structure (ARI between the PREF labelings of two folds); vertical axis: preservation of the groups in the calibrated lists (ARI between PREF and C@1.0, mean over recommenders). Hollow markers: near-trivial structures (effective number of groups below 1.5).}
    \label{fig:description_stability}
\end{figure*}

\subsection{Scalability}
\label{sec:scalability}
Table~\ref{tab:scalability} and Fig.~\ref{fig:scalability} report the run time of fitting each model on the preference distributions and projecting the same number of users onto it. Three groups of models emerge. The coarse partition and mixture models (K-Means, BKM, Birch, FCM, GM, BGM) and three detectors (IF, OCSVM-SGD, EE) grow approximately linearly with the number of users (exponents between 0.6 and 1.2) and take at most 3 seconds for 64 thousand users. The density models, LOF, and the kernel OCSVM grow approximately quadratically (exponents between 1.8 and 2.1): DBSCAN takes 95 seconds, OCSVM 45 seconds, LOF 21 seconds, and OPTICS 325 seconds for 64 thousand users. Agglomerative and Spectral clustering grow faster than quadratically in time (exponents of 2.3 and 2.8; 81 seconds for Spectral with 16 thousand users) and store dense $|U|\times|U|$ matrices, which limits them to tens of thousands of users on a single machine. Widening the genre space from 24 to 384 dimensions has a small effect on most models (at most a few seconds), with the exception of the Elliptic Envelope (39 seconds), whose covariance estimation grows quadratically with the number of dimensions, and of the density models.

The cost of the protocol is dominated by one fit per fold on PREF, since the other stages are only projected. The projection is linear in the number of users for the centroid, mixture, tree, and linear models (at most 0.2 seconds for 64 thousand users), whereas the density models, LOF, and OCSVM compare each projected user with the reference users (9 to 49 seconds for 64 thousand users). Fitting once and projecting is cheaper than fitting one model per stage, as in the first version of this study, which multiplies the fitting cost by the number of stages (13 here). The other quadratic component is the Silhouette, which took 3 to 5 seconds for 16 thousand users and must be computed on a user sample for larger datasets. The distributions themselves are sparse products of the user-item and item-genre matrices, linear in the number of interactions. For populations of millions of users, the evidence above points to coarse partition models, which are also the ones that showed both descriptive quality and stability; mini-batch variants of K-Means, sampled Silhouette, and approximate nearest-neighbor search for projecting density models are the natural next steps.

\begin{table}[!t]
\centering
\caption{Run time (seconds, one CPU thread) of fitting a labeling model on the preference distributions and projecting the same number of users, for resampled Twitter Movies users; $b$: slope of $\log t$ on $\log |U|$ (empirical complexity exponent); last columns: time with 5852 users and wider genre spaces. --: not run (memory limit or time budget). $^\dagger$: no configuration was eligible in the search; timed with $m{=}10$ and the Euclidean distance. Single measurements, without repetitions or intervals.}
\label{tab:scalability}
\scriptsize
\setlength{\tabcolsep}{2.5pt}
\begin{tabular}{lrrrrrrr}
\toprule
Model & $|U|{=}$4k & $|U|{=}$16k & $|U|{=}$64k & $b$ & $|G|{=}24$ & $|G|{=}96$ & $|G|{=}384$ \\
\midrule
K-Means & 0.01 & 0.04 & 0.20 & 0.97 & 0.01 & 0.05 & 0.24 \\
BKM & 0.00 & 0.01 & 0.04 & 0.88 & 0.00 & 0.01 & 0.05 \\
Agglomerative & 0.29 & 6.74 & -- & 2.27 & 0.75 & 1.01 & 2.82 \\
Spectral & 1.64 & 81.00 & -- & 2.83 & 5.44 & 5.41 & 8.33 \\
Birch & 0.02 & 0.08 & 0.32 & 0.99 & 0.03 & 0.21 & 2.00 \\
FCM & 0.19 & 0.71 & 3.03 & 1.01 & 0.25 & 0.99 & 4.28 \\
GM & 0.02 & 0.08 & 0.53 & 1.09 & 0.04 & 0.14 & 1.73 \\
BGM & 0.02 & 0.24 & 1.27 & 1.21 & 0.13 & 0.19 & 2.81 \\
DBSCAN & 0.34 & 5.97 & 95.10 & 2.05 & 0.73 & 3.83 & 20.22 \\
OPTICS$^\dagger$ & 1.72 & 15.79 & 325.09 & 1.78 & 2.98 & 5.84 & 29.15 \\
IF & 0.11 & 0.21 & 0.61 & 0.58 & 0.12 & 0.13 & 0.15 \\
LOF & 0.11 & 1.42 & 21.03 & 1.85 & 0.22 & 0.38 & 1.09 \\
OCSVM & 0.15 & 2.46 & 45.33 & 2.04 & 0.31 & 0.41 & 1.94 \\
OCSVM-SGD & 0.00 & 0.01 & 0.04 & 1.04 & 0.00 & 0.01 & 0.13 \\
EE & 0.30 & 0.69 & 3.04 & 0.72 & 0.37 & 1.75 & 39.25 \\
\bottomrule
\end{tabular}
\end{table}

\begin{figure*}[!t]
    \centering
    \includegraphics[width=\linewidth]{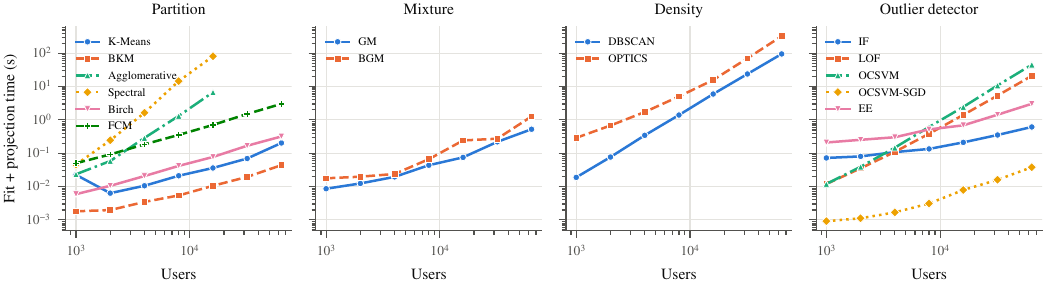}
    \caption{Run time of fitting a model on the preference distributions and projecting the same number of users (log-log scale; resampled Twitter Movies users, one CPU thread). Agglomerative and Spectral were limited to 16 thousand users (memory). OPTICS was timed with a reference configuration ($m=10$, Euclidean).}
    \label{fig:scalability}
\end{figure*}

\subsection{Discussion}
\label{sec:discussion}
The revised analysis gives a different picture from the one usually assumed when users are grouped by their tastes: with genre distributions computed by the class-weighted strategy, the users form a coarse split rather than many well-separated groups (Section~\ref{sec:rq1}). Grouping users into a few categories, such as niche, blockbuster, and diverse~\cite{Abdollahpouri:2019:Unfairness, Naghiaei:2022:UnfairnessBook}, is therefore not contradicted by the data, but the meaning of such categories depends on how the distribution is computed; data-driven groupings with dozens of groups are not supported by our measurements.

Along the pipeline, the main structural event is not calibration but candidate generation, which erases the users' group membership (Sections~\ref{sec:rq2} and~\ref{sec:rq3}); how much of it calibration can restore depends on the candidates it receives. This makes group preservation a useful complement to the per-user calibration metrics: KL, MACE, and MRMC~\cite{Steck:2018:Calib, Silva:2021:Exploiting} compare each user's $P$ and $Q$ in isolation and cannot show whether a user is moved to the region of another group of users.

Finally, two findings concern the calibration method rather than the structure. First, with $C_{emanon2}$ and a linear trade-off, every $\lambda$ from 0.1 to 1.0 produces lists with the same genres and practically the same miscalibration, although with partly different items (Section~\ref{sec:manipulation}), so the 11 values of $\lambda$ commonly evaluated in the literature do not explore the trade-off. Second, the class-weighted strategy encodes the presence of a genre more strongly than its importance, which makes rare single-genre categories decisive for both the structure and the calibrated lists; the representation of the distribution should therefore be chosen or standardized with this in mind.

\subsection{Practical Implications}
\label{sec:implications}
Table~\ref{tab:guide} translates the findings into recommendations for monitoring calibrated recommender systems.

\begin{table*}[!t]
\centering
\caption{Which labeling model to use for which monitoring purpose, based on the evaluated setting.}
\label{tab:guide}
\footnotesize
\begin{tabularx}{\linewidth}{>{\raggedright\arraybackslash}p{3.2cm}>{\raggedright\arraybackslash}p{3.6cm}>{\raggedright\arraybackslash}X}
\toprule
Purpose & Recommended & What to monitor and why \\
\midrule
Group-level reporting and fairness audits (per-group metrics, group-level calibration weights) & K-Means, BKM, or FCM with $k$ selected by the mean Silhouette over folds (here $k=2$--4) & Report the cross-fold ARI and $N_{\mathrm{eff}}$ before using the groups; use them only if the structure is reproducible and non-trivial (here, cross-fold ARI $\approx0.7$ on MovieLens and Twitter Movies, but below 0.5 on Yahoo Movies). Characterize the groups (e.g., the genre with the largest centroid spread) before naming them. \\
Detecting whether candidate generation changes the users' group assignments & Same coarse partition, projected onto the candidate distribution & ARI, $\kappa$, and the share of the largest group at the candidate stage. An ARI close to zero together with a growing largest group indicates that the preference assignments are lost and users concentrate in one group; whether they also become more similar requires a dispersion measure, such as the mean distance between users. Per-user calibration metrics show neither. \\
Verifying that calibration restores the users' structure & Same coarse partition & ARI or $\kappa$ between PREF and the calibrated lists, with the uncalibrated list as baseline; report retention for interpretability (here 70\%--98\% of the users kept their group, depending on the recommender). \\
Tuning $\lambda$ & Structural measures as a guardrail, together with relevance and calibration metrics & Check first whether the lists change with $\lambda$, both in their items (overlap between calibrated lists, not only with C@0.0) and in their genres; with an unbounded divergence such as $C_{emanon2}$, all $\lambda\ge0.1$ may give the same genres, and the trade-off must be explored at smaller weights or with a normalized divergence. \\
Monitoring atypical users & Elliptic Envelope (or Isolation Forest) with a fixed contamination & Jaccard of the flagged users across stages against its chance level; do not interpret the typical/atypical split as preference groups. LOF and OCSVM-SGD were the least stable. \\
Fine-grained taste segmentation & Not supported with genre distributions & Partitions with tens of groups and the density models were neither cohesive nor reproducible; richer attributes (tags) or other representations are needed. \\
\bottomrule
\end{tabularx}
\end{table*}

\section{Conclusions and Future Work}
\label{sec:final}
We investigated the structure of the genre distributions produced along a calibrated movie recommendation pipeline, from users' preferences to candidate items and to the uncalibrated and calibrated top-10 lists, by projecting users at each stage onto the groups that 15 labeling models identified in the preferences.

The preference distributions derived with the class weighted strategy have a weak and coarse structure: almost all partition and mixture models find two to four groups with a Silhouette of at most 0.32, reproducible for partition models on the two larger datasets and dominated by rare single-genre categories, because this strategy encodes the presence of a genre more strongly than its importance, whereas fine-grained structures are neither cohesive nor reproducible. After candidate generation, the users' assignments to the preference groups agree only at chance level and concentrate in one group, although the users do not always become more similar; the uncalibrated top-10 list does not recover the assignments, and calibration restores a large part of them, bounded by what the candidates of each recommender preserved. In the evaluated configuration, weights from $\lambda=0.1$ to 1.0 have no further structural effect: they replace part of the recommended items, but keep the genres of the lists and their miscalibration. Outlier detectors are useful to monitor atypical users, but they do not describe groups, and their stability is not evidence of structural understanding.

As future work, we will (i) evaluate distribution representations that encode the importance of a genre rather than its presence (e.g., normalized or standardized distributions, and tags with hundreds of dimensions); (ii) evaluate normalized divergences, smaller trade-off weights, and a relevance term normalized by the highest-scored candidates, so that the calibration weight explores the trade-off; (iii) extend the analysis to other domains, such as music, books, and points of interest, and to larger datasets with scalable models; and (iv) conduct user studies to relate group preservation to user satisfaction.

\subsection{Limitations}
\label{sec:limitations}
The protocol only requires a user-by-attribute distribution at each stage of the pipeline and can be applied to any domain or attribute, but the observed patterns were obtained in a specific experimental setting and should not be read as general properties of calibrated recommender systems.

\textit{Domain and attributes.} All datasets belong to the movie domain and all distributions are derived from genres, which yield low-dimensional spaces (18 to 24 dimensions) in which each item has few, uniformly weighted attributes. Other domains (e.g., repeated consumption in music, short item lifetimes in news) and other attributes (tags with hundreds of sparse dimensions, single-valued categories, popularity groups~\cite{Abdollahpouri:2021:POP}) may produce different structures. Our comparison with the niche, blockbuster, and diverse groups~\cite{Abdollahpouri:2019:Unfairness, Naghiaei:2022:UnfairnessBook} concerns genre-based preferences, not popularity-based calibration.

\textit{Representation.} The structure we found depends on the class-weighted strategy (Section~\ref{sec:discussion}); other derivations of the distribution may produce other structures.

\textit{Recommendation pipeline.} We evaluated three matrix-factorization recommenders, one trade-off (Equation~\ref{eq:tradeoff}) with one divergence ($C_{emanon2}$), one greedy selector, candidate sets of 100 items, and top-10 lists. With this divergence, all weights from 0.1 to 1.0 produced lists with the same genres and practically the same miscalibration, although with partly different items; with a normalized divergence or weights between 0 and 0.1, the structure may depend on $\lambda$. Calibration reduced the relevance of ALS and BPR, and SVD had a very low relevance throughout (Section~\ref{sec:manipulation}). Part of this loss comes from the relevance term: $S_{ndcg}$ is normalized by the ideal ordering of the same items, so it rewards lists in decreasing order of score rather than high scores. A relevance term normalized by the highest-scored candidates would reward high scores and may change both the relevance and the structure of the calibrated lists.

\textit{Users and evaluation.} We kept only users with more than 30 relevant interactions, so the results describe users with substantial histories. The relevance threshold of 4 was applied to all datasets and is lenient on the 0--10 scale of Twitter Movies, where 96.6\% of the interactions are relevant; with a threshold of 8, proportional to that of the five-point scales, the same filters would keep 2{,}944 instead of 5{,}852 users, and the structure of this dataset may differ. The folds share training interactions, so the confidence intervals and tests are approximate. The projection of the users of later stages onto the reference groups is exact for the models with out-of-sample prediction and approximate for Agglomerative and Spectral clustering (projection fidelity between 0.91 and 0.97 in ARI) and LOF (0.89--0.90). The outlier detectors were evaluated with a single contamination level (10\%).

\textit{Scale.} The largest dataset has 5,852 users; the scalability analysis relies on resampled users and widened genre spaces, which measure the run time but not how the structure itself changes with scale.

\section*{Acknowledgments}
This study was financed by Coordenação de Aperfeiçoamento de Pessoal de Nível Superior - Brasil (CAPES) - Finance Code 88887.685243 / 2022-0.

\bibliographystyle{IEEEtran}
\bibliography{references}

@article{Silva:2025:Timeaware,
author = {da Silva, Diego Corr\^{e}a and Jannach, Dietmar and Dur\~{a}o, Frederico Ara\'{u}jo},
title = {Considering Time and Feature Entropy in Calibrated Recommendations},
year = {2025},
_publisher = {Association for Computing Machinery},
_address = {New York, NY, USA},
issn = {2157-6904},
url = {https://doi.org/10.1145/3716858},
doi = {10.1145/3716858},
journal = {ACM Trans. Intell. Syst. Technol.},
month = feb,
keywords = {Recommender Systems, Calibration, Entropy, Time-Awareness}
}

@inproceedings{Arthur:2007:SODA,
    author = {Arthur, David and Vassilvitskii, Sergei},
    title = {K-Means++: The Advantages of Careful Seeding},
    year = {2007},
    isbn = {9780898716245},
    _publisher = {Society for Industrial and Applied Mathematics},
    _address = {USA},
    booktitle = {Proceedings of the Eighteenth Annual ACM-SIAM Symposium on Discrete Algorithms},
    pages = {1027–1035},
    numpages = {9},
    _location = {New Orleans, Louisiana},
    _series = {SODA '07},
    organization={Society for Industrial and Applied Mathematics}
}

@article{Di:2018:Bisecting,
    author = {Di, Jian and Gou, Xinyue},
    year = {2018},
    month = {01},
    pages = {588-595},
    title = {Bisecting K-means Algorithm Based on K-valued Selfdetermining and Clustering Center Optimization},
    journal = {Journal of Computers},
    doi = {10.17706/jcp.13.6.588-595}
}

@inproceedings{Schubert:2021:LWDA,
  title={HACAM: Hierarchical Agglomerative Clustering Around Medoids-and its Limitations.},
  author={Schubert, Erich},
  booktitle={LWDA},
  pages={191--204},
  year={2021},
_organization={LWDA}
}

@article{Damle:2018:Spectral,
    author = {Damle, Anil and Minden, Victor and Ying, Lexing},
    title = "{Simple, direct and efficient multi-way spectral clustering}",
    journal = {Information and Inference: A Journal of the IMA},
    volume = {8},
    number = {1},
    pages = {181-203},
    year = {2018},
    month = {06},
    issn = {2049-8772},
    doi = {10.1093/imaiai/iay008},
    url = {https://doi.org/10.1093/imaiai/iay008},
    eprint = {https://academic.oup.com/imaiai/article-pdf/8/1/181/28053156/iay008.pdf},
}

@inproceedings{Zhang:1996:BIRCH,
    author = {Zhang, Tian and Ramakrishnan, Raghu and Livny, Miron},
    title = {BIRCH: An Efficient Data Clustering Method for Very Large Databases},
    year = {1996},
    isbn = {0897917944},
    _publisher = {Association for Computing Machinery},
    _address = {New York, NY, USA},
    url = {https://doi.org/10.1145/233269.233324},
    doi = {10.1145/233269.233324},
    booktitle = {Proceedings of the 1996 ACM SIGMOD International Conference on Management of Data},
    pages = {103–114},
    numpages = {12},
    _location = {Montreal, Quebec, Canada},
    _series = {SIGMOD '96},
_organization={ACM SIGMOD International Conference on Management of Data}
}

@article{Schubert:2017:DBSCAN,
    author = {Schubert, Erich and Sander, J\"{o}rg and Ester, Martin and Kriegel, Hans Peter and Xu, Xiaowei},
    title = {DBSCAN Revisited, Revisited: Why and How You Should (Still) Use DBSCAN},
    year = {2017},
    issue_date = {September 2017},
    _publisher = {Association for Computing Machinery},
    _address = {New York, NY, USA},
    volume = {42},
    number = {3},
    issn = {0362-5915},
    url = {https://doi.org/10.1145/3068335},
    doi = {10.1145/3068335},
    journal = {ACM Trans. Database Syst.},
    month = {jul},
    articleno = {19},
    numpages = {21},
    keywords = {range-search complexity, density-based clustering, DBSCAN}
}

@inproceedings{Ankerst:1999:Optics,
    author = {Ankerst, Mihael and Breunig, Markus M. and Kriegel, Hans-Peter and Sander, J\"{o}rg},
    title = {OPTICS: Ordering Points to Identify the Clustering Structure},
    year = {1999},
    isbn = {1581130848},
    _publisher = {Association for Computing Machinery},
    _address = {New York, NY, USA},
    url = {https://doi.org/10.1145/304182.304187},
    doi = {10.1145/304182.304187},
    booktitle = {Proceedings of the 1999 ACM SIGMOD International Conference on Management of Data},
    pages = {49–60},
    numpages = {12},
    keywords = {database mining, visualization, cluster analysis},
    _location = {Philadelphia, Pennsylvania, USA},
    _series = {SIGMOD '99},
    _organization={ACM SIGMOD International Conference on Management of Data}
}

@misc{Dias:2019:Fuzzy,
  author       = {Madson Luiz Dantas Dias},
  title        = {fuzzy-c-means: An implementation of Fuzzy $C$-means clustering algorithm.},
  month        = may,
  year         = 2019,
  _publisher    = {Zenodo},
  doi          = {10.5281/zenodo.3066222},
  url          = {https://git.io/fuzzy-c-means},
howpublished={github}
}

@article{YANG20123950,
title = {A robust EM clustering algorithm for Gaussian mixture models},
journal = {Pattern Recognition},
volume = {45},
number = {11},
pages = {3950-3961},
year = {2012},
issn = {0031-3203},
doi = {https://doi.org/10.1016/j.patcog.2012.04.031},
url = {https://www.sciencedirect.com/science/article/pii/S0031320312002117},
author = {Miin-Shen Yang and Chien-Yo Lai and Chih-Ying Lin},
}

@ARTICLE{Roberts:1998:Bayesian,

  author={Roberts, S.J. and Husmeier, D. and Rezek, I. and Penny, W.},

  journal={IEEE Transactions on Pattern Analysis and Machine Intelligence}, 

  title={Bayesian approaches to Gaussian mixture modeling}, 

  year={1998},

  volume={20},

  number={11},

  pages={1133-1142},

  doi={10.1109/34.730550}
  }

@article{Peter:1999:Envelope,
author = { Peter J.   Rousseeuw  and  Katrien   Van   Driessen },
title = {A Fast Algorithm for the Minimum Covariance Determinant Estimator},
journal = {Technometrics},
volume = {41},
number = {3},
pages = {212-223},
year  = {1999},
_publisher = {Taylor \& Francis},
doi = {10.1080/00401706.1999.10485670},

URL = {https://www.tandfonline.com/doi/abs/10.1080/00401706.1999.10485670},
eprint = {https://www.tandfonline.com/doi/pdf/10.1080/00401706.1999.10485670}

}

@INPROCEEDINGS{Liu:2008:IF,

  author={Liu, Fei Tony and Ting, Kai Ming and Zhou, Zhi-Hua},

  booktitle={2008 Eighth IEEE International Conference on Data Mining}, 
    _organization={IEEE},

  title={Isolation Forest}, 

  year={2008},

  volume={},

  number={},

  pages={413-422},

  doi={10.1109/ICDM.2008.17}}

@inproceedings{Breunig:2000:LOF,
author = {Breunig, Markus M. and Kriegel, Hans-Peter and Ng, Raymond T. and Sander, J\"{o}rg},
title = {LOF: Identifying Density-Based Local Outliers},
year = {2000},
isbn = {1581132174},
_publisher = {Association for Computing Machinery},
_address = {New York, NY, USA},
url = {https://doi.org/10.1145/342009.335388},
doi = {10.1145/342009.335388},
abstract = {For many KDD applications, such as detecting criminal activities in E-commerce, finding the rare instances or the outliers, can be more interesting than finding the common patterns. Existing work in outlier detection regards being an outlier as a binary property. In this paper, we contend that for many scenarios, it is more meaningful to assign to each object a degree of being an outlier. This degree is called the local outlier factor (LOF) of an object. It is local in that the degree depends on how isolated the object is with respect to the surrounding neighborhood. We give a detailed formal analysis showing that LOF enjoys many desirable properties. Using real-world datasets, we demonstrate that LOF can be used to find outliers which appear to be meaningful, but can otherwise not be identified with existing approaches. Finally, a careful performance evaluation of our algorithm confirms we show that our approach of finding local outliers can be practical.},
booktitle = {Proceedings of the 2000 ACM SIGMOD International Conference on Management of Data},
_organization={ACM SIGMOD International Conference on Management of Data},
pages = {93–104},
numpages = {12},
keywords = {outlier detection, database mining},
_location = {Dallas, Texas, USA},
_series = {SIGMOD '00}
}

@article{scholkopf2001estimating,
  title={Estimating the support of a high-dimensional distribution},
  author={Sch{\"o}lkopf, Bernhard and Platt, John C and Shawe-Taylor, John and Smola, Alex J and Williamson, Robert C},
  journal={Neural computation},
  volume={13},
  number={7},
  pages={1443--1471},
  year={2001},
  _publisher={MIT Press One Rogers Street, Cambridge, MA 02142-1209, USA journals-info~…}
}

@article{ROUSSEEUW:1987:JCAM,
    title = {Silhouettes: A graphical aid to the interpretation and validation of cluster analysis},
    journal = {Journal of Computational and Applied Mathematics},
    volume = {20},
    pages = {53-65},
    year = {1987},
    issn = {0377-0427},
    doi = {https://doi.org/10.1016/0377-0427(87)90125-7},
    url = {https://www.sciencedirect.com/science/article/pii/0377042787901257},
    author = {Peter J. Rousseeuw}
}

@inproceedings{Kamishima:2012:Bubble,
	author 		= {Toshihiro Kamishima and Shotaro Akaho and Hideki Asoh},
	title 		= {Enhancement of the neutrality in recommendation},
	booktitle 	= {Proc. of the 2nd Workshop on Human Decision Making in Recommender Systems},
	year 		= {2012},
	month		= {9},
	pages 		= {8--14},
	_location	= {Dublin, Ireland},
	_publisher 	= {ACM},
	_address 	= {New York, NY, USA},
	url			= {http://ceur-ws.org/Vol-893/paper2.pdf},
    _organization={ACM Workshop on Human Decision Making in Recommender Systems}
}

@article{Harper:2015:Movielens,
    author = {Harper, F. Maxwell and Konstan, Joseph A.},
    title = {The MovieLens Datasets: History and Context},
    year = {2015},
    issue_date = {January 2016},
    _publisher = {Association for Computing Machinery},
    _address = {New York, NY, USA},
    volume = {5},
    number = {4},
    issn = {2160-6455},
    url = {https://doi.org/10.1145/2827872},
    doi = {10.1145/2827872},
    abstract = {The MovieLens datasets are widely used in education, research, and industry. They are downloaded hundreds of thousands of times each year, reflecting their use in popular press programming books, traditional and online courses, and software. These datasets are a product of member activity in the MovieLens movie recommendation system, an active research platform that has hosted many experiments since its launch in 1997. This article documents the history of MovieLens and the MovieLens datasets. We include a discussion of lessons learned from running a long-standing, live research platform from the perspective of a research organization. We document best practices and limitations of using the MovieLens datasets in new research.},
    journal = {ACM Trans. Interact. Intell. Syst.},
    month = {dec},
    articleno = {19},
    numpages = {19},
    keywords = {Datasets, recommendations, ratings, MovieLens}
}

@inproceedings{Steck:2018:Calib,
    author = {Steck, Harald},
    title = {Calibrated Recommendations},
    year = {2018},
    isbn = {9781450359016},
    _publisher = {Association for Computing Machinery},
    _address = {New York, NY, USA},
    url = {https://doi.org/10.1145/3240323.3240372},
    doi = {10.1145/3240323.3240372},
    booktitle = {Proceedings of the 12th ACM Conference on Recommender Systems},
    pages = {154–162},
    numpages = {9},
    keywords = {diversity, recommender systems, calibration, fairness},
    _location = {Vancouver, British Columbia, Canada},
    _series = {RecSys '18},
    _organization={ACM Conference on Recommender Systems}
}

@inproceedings{Kaya:2019:Intent,
	author 		= {Kaya, Mesut and Bridge, Derek},
	title 		= {A Comparison of Calibrated and Intent-Aware Recommendations},
	year 		= {2019},
	isbn 		= {9781450362436},
	_publisher 	= {Association for Computing Machinery},
	_address 	= {New York, NY, USA},
	url 		= {https://doi.org/10.1145/3298689.3347045},
	doi 		= {10.1145/3298689.3347045},
	booktitle 	= {Proceedings of the 13th ACM Conference on Recommender Systems},
	pages 		= {151–159},
	numpages 	= {9},
	keywords 	= {diversity, intent-aware, calibration},
	_location 	= {Copenhagen, Denmark},
	_series 		= {RecSys '19},
    _organization={ACM Conference on Recommender Systems}
}

@misc{Abdollahpouri:2019:Unfairness,
      title={The Unfairness of Popularity Bias in Recommendation}, 
      author={Abdollahpouri, Himan and Mansoury, Masoud and Burke, Robin and Mobasher, Bamshad},
      year={2019},
      eprint={1907.13286},
      archivePrefix={arXiv},
      primaryClass={cs.IR},
      howpublished={pre-print}
}

@inproceedings{Zhao:2020:Distortion,
author = {Zhao, Xing and Zhu, Ziwei and Alfifi, Majid and Caverlee, James},
title = {Addressing the Target Customer Distortion Problem in Recommender Systems},
year = {2020},
isbn = {9781450370233},
_publisher = {Association for Computing Machinery},
_address = {New York, NY, USA},
url = {https://doi.org/10.1145/3366423.3380065},
doi = {10.1145/3366423.3380065},
abstract = {Predicting the potential target customers for a product is essential. However, traditional recommender systems typically aim to optimize an engagement metric without considering the overall distribution of target customers, thereby leading to serious distortion problems. In this paper, we conduct a data-driven study to reveal several distortions that arise from conventional recommenders. Toward overcoming these issues, we propose a target customer re-ranking algorithm to adjust the population distribution and composition in the Top-k target customers of an item while maintaining recommendation quality. By applying this proposed algorithm onto a real-world dataset, we find the proposed method can effectively make the class distribution of items’ target customers close to the desired distribution, thereby mitigating distortion.},
booktitle = {Proceedings of The Web Conference 2020},
pages = {2969–2975},
numpages = {7},
keywords = {Calibration, Distribution Distortion, Recommendation System},
_location = {Taipei, Taiwan},
_series = {WWW '20},
_organization={The Web Conference}
}

@inproceedings{Zhao:2021:Rabbit,
author = {Zhao, Xing and Zhu, Ziwei and Caverlee, James},
title = {Rabbit Holes and Taste Distortion: Distribution-Aware Recommendation with Evolving Interests},
year = {2021},
isbn = {9781450383127},
_publisher = {Association for Computing Machinery},
_address = {New York, NY, USA},
url = {https://doi.org/10.1145/3442381.3450099},
doi = {10.1145/3442381.3450099},
abstract = {To mitigate the rabbit hole effect in recommendations, conventional distribution-aware recommendation systems aim to ensure that a user’s prior interest areas are reflected in the recommendations that the system makes. For example, a user who historically prefers comedies to dramas by 2:1 should see a similar ratio in recommended movies. Such approaches have proven to be an important building block for recommendation tasks. However, existing distribution-aware approaches enforce that the target taste distribution should exactly match a user’s prior interests (typically revealed through training data), based on the assumption that users’ taste distribution is fundamentally static. This assumption can lead to large estimation errors. We empirically identify this taste distortion problem through a data-driven study over multiple datasets. We show how taste preferences dynamically shift and how the design of a calibration mechanism should be designed with these shifts in mind. We further demonstrate how to incorporate these shifts into a taste enhanced calibrated recommender system, which results in simultaneously mitigated both the rabbit hole effect and taste distortion problem.},
booktitle = {Proceedings of the Web Conference 2021},
pages = {888–899},
numpages = {12},
keywords = {Bias, Distortion, Diversification, Recommendation, Distribution},
_location = {Ljubljana, Slovenia},
_series = {WWW '21},
_organization={The Web Conference}
}

@article{Silva:2021:Exploiting,
	title = {Exploiting Personalized Calibration and Metrics for Fairness Recommendation},
	journal = {Expert Systems with Applications},
	pages = {115112},
	year = {2021},
	issn = {0957-4174},
	doi = {https://doi.org/10.1016/j.eswa.2021.115112},
	url = {https://www.sciencedirect.com/science/article/pii/S0957417421005534},
	author = {Diego Corrêa da Silva and Marcelo Garcia Manzato and Frederico Araújo Durão}
}

@inproceedings{Lin:2020:Collaborative,
    author 		= {Lin, Kun and Sonboli, Nasim and Mobasher, Bamshad and Burke, Robin},
    title 		= {Calibration in Collaborative Filtering Recommender Systems: A User-Centered Analysis},
    year 		= {2020},
    isbn 		= {9781450370981},
    _publisher 	= {Association for Computing Machinery},
    _address 	= {New York, NY, USA},
    url 		= {https://doi.org/10.1145/3372923.3404793},
    doi 		= {10.1145/3372923.3404793},
    booktitle 	= {Proceedings of the 31st ACM Conference on Hypertext and Social Media},
    pages 		= {197–206},
    numpages 	= {10},
    keywords 	= {bias amplification, calibration, fairness, recommendation algorithms, algorithmic bias},
    _location 	= {Virtual Event, USA},
    _series 		= {HT '20},
    _organization={ACM Conference on Hypertext and Social Media},
}

@inproceedings{Starychfojtu:2021:Recepies,
author = {Starychfojtu, Josef and Peska, Ladislav},
title = {SmartRecepies: Towards Cooking and Food Shopping Integration via Mobile Recipes Recommender System},
year = {2021},
isbn = {9781450389228},
_publisher = {Association for Computing Machinery},
_address = {New York, NY, USA},
url = {https://doi.org/10.1145/3428757.3429096},
doi = {10.1145/3428757.3429096},
booktitle = {Proceedings of the 22nd International Conference on Information Integration and Web-Based Applications \& Services},
pages = {144–148},
numpages = {5},
keywords = {recipes recommendation, mobile applications, calibration},
_location = {Chiang Mai, Thailand},
_series = {iiWAS '20},
_organization={International Conference on Information Integration and Web-Based Applications \& Services}
}

@inbook{Abdollahpouri:2021:POP,
	author = {Abdollahpouri, Himan and Mansoury, Masoud and Burke, Robin and Mobasher, Bamshad and Malthouse, Edward},
	title = {User-Centered Evaluation of Popularity Bias in Recommender Systems},
	year = {2021},
	isbn = {9781450383660},
	_publisher = {Association for Computing Machinery},
	_address = {New York, NY, USA},
	url = {https://doi.org/10.1145/3450613.3456821},
	booktitle = {Proceedings of the 29th ACM Conference on User Modeling, Adaptation and Personalization},
	pages = {119–129},
	numpages = {11}
}

@inproceedings{Seymen:2021:Constraint,
	author = {Seymen, Sinan and Abdollahpouri, Himan and Malthouse, Edward C.},
	title = {A Constrained Optimization Approach for Calibrated Recommendations},
	year = {2021},
	isbn = {9781450384582},
	_publisher = {Association for Computing Machinery},
	_address = {New York, NY, USA},
	url = {https://doi.org/10.1145/3460231.3478857},
	doi = {10.1145/3460231.3478857},
	booktitle = {Fifteenth ACM Conference on Recommender Systems},
	pages = {607–612},
	numpages = {6},
	keywords = {Recommender systems, calibration, multi-objective, optimization},
	_location = {Amsterdam, Netherlands},
	_series = {RecSys '21},
    _organization={ACM Conference on Recommender Systems}
}

@Article{Evaggelia:2021:Overview,
author={Pitoura, Evaggelia
and Stefanidis, Kostas
and Koutrika, Georgia},
title={Fairness in rankings and recommendations: an overview},
journal={The VLDB Journal},
year={2022},
month={May},
day={01},
volume={31},
number={3},
pages={431-458},
issn={0949-877X},
doi={10.1007/s00778-021-00697-y},
url={https://doi.org/10.1007/s00778-021-00697-y}
}

@article{Jannach:2022:MORS,
	title={Multi-Objective Recommender Systems: Survey and Challenges},
	author={Jannach, Dietmar},
	booktitle 	= {Proceedings of the 16th ACM Conference on Recommender Systems},
	_series 		= {RecSys '22},
	year 		= {2022},
	_location 	= {Seattle, USA},
	url 		= {https://web-ainf.aau.at/pub/jannach/files/Workshop_MORS_2022.pdf},
	_publisher 	= {ACM},
	_address 	= {New York, NY, USA},
}

@article{Yunqi:2022:Survey,
author = {Li, Yunqi and Chen, Hanxiong and Xu, Shuyuan and Ge, Yingqiang and Tan, Juntao and Liu, Shuchang and Zhang, Yongfeng},
title = {Fairness in Recommendation: Foundations, Methods, and Applications},
year = {2023},
issue_date = {October 2023},
_publisher = {Association for Computing Machinery},
_address = {New York, NY, USA},
volume = {14},
number = {5},
issn = {2157-6904},
url = {https://doi.org/10.1145/3610302},
doi = {10.1145/3610302},
abstract = {As one of the most pervasive applications of machine learning, recommender systems are playing an important role on assisting human decision-making. The satisfaction of users and the interests of platforms are closely related to the quality of the generated recommendation results. However, as a highly data-driven system, recommender system could be affected by data or algorithmic bias and thus generate unfair results, which could weaken the reliance of the systems. As a result, it is crucial to address the potential unfairness problems in recommendation settings. Recently, there has been growing attention on fairness considerations in recommender systems with more and more literature on approaches to promote fairness in recommendation. However, the studies are rather fragmented and lack a systematic organization, thus making it difficult to penetrate for new researchers to the domain. This motivates us to provide a systematic survey of existing works on fairness in recommendation. This survey focuses on the foundations for fairness in recommendation literature. It first presents a brief introduction about fairness in basic machine learning tasks such as classification and ranking to provide a general overview of fairness research, as well as introduce the more complex situations and challenges that need to be considered when studying fairness in recommender systems. After that, the survey will introduce fairness in recommendation with a focus on the taxonomies of current fairness definitions, the typical techniques for improving fairness, as well as the datasets for fairness studies in recommendation. The survey also talks about the challenges and opportunities in fairness research with the hope of promoting the fair recommendation research area and beyond.},
journal = {ACM Trans. Intell. Syst. Technol.},
month = oct,
articleno = {95},
numpages = {48},
keywords = {machine learning, recommender system, Fairness}
}

@Article{Deldjoo:2022:Survey,
    author={Deldjoo, Yashar
    and Jannach, Dietmar
    and Bellogin, Alejandro
    and Difonzo, Alessandro
    and Zanzonelli, Dario},
    title={Fairness in recommender systems: research landscape and future directions},
    journal={User Modeling and User-Adapted Interaction},
    year={2024},
    month={Mar},
    day={01},
    volume={34},
    number={1},
    pages={59-108},
    issn={1573-1391},
    doi={10.1007/s11257-023-09364-z},
    url={https://doi.org/10.1007/s11257-023-09364-z}
}

@article{Yifan:2022:Survey,
	author = {Wang, Yifan and Ma, Weizhi and Zhang*, Min and Liu, Yiqun and Ma, Shaoping},
	title = {A Survey on the Fairness of Recommender Systems},
	year = {2022},
	_publisher = {Association for Computing Machinery},
	_address = {New York, NY, USA},
	issn = {1046-8188},
	url = {https://doi.org/10.1145/3547333},
	doi = {10.1145/3547333},
	abstract = {Recommender systems are an essential tool to relieve the information overload challenge and play an important role in people’s daily lives. Since recommendations involve allocations of social resources (e.g., job recommendation), an important issue is whether recommendations are fair. Unfair recommendations are not only unethical but also harm the long-term interests of the recommender system itself. As a result, fairness issues in recommender systems have recently attracted increasing attention. However, due to multiple complex resource allocation processes and various fairness definitions, the research on fairness in recommendation is scattered. To fill this gap, we review over 60 papers published in top conferences/journals, including TOIS, SIGIR, and WWW. First, we summarize fairness definitions in the recommendation and provide several views to classify fairness issues. Then, we review recommendation datasets and measurements in fairness studies and provide an elaborate taxonomy of fairness methods in the recommendation. Finally, we conclude this survey by outlining some promising future directions.},
	note = {Just Accepted},
	journal = {ACM Trans. Inf. Syst.},
	month = {jun},
	keywords = {fairness, recommendation, survey}
}

@inproceedings{Naghiaei:2022:Towards,
	author = {Naghiaei, Mohammadmehdi and Rahmani, Hossein A. and Aliannejadi, Mohammad and Sonboli, Nasim},
	title = {Towards Confidence-Aware Calibrated Recommendation},
	year = {2022},
	isbn = {9781450392365},
	_publisher = {Association for Computing Machinery},
	_address = {New York, NY, USA},
	url = {https://doi.org/10.1145/3511808.3557713},
	doi = {10.1145/3511808.3557713},
	booktitle = {Proceedings of the 31st ACM International Conference on Information and Knowledge Management},
	pages = {4344–4348},
	numpages = {5},
	keywords = {re-ranking, recommender systems, calibration, confidence},
	_location = {Atlanta, GA, USA},
	_series = {CIKM '22},
    _organization={}
}

@article{Silva:2022:benchmark,
title = {Benchmarking fairness measures for calibrated recommendation systems on movies domain},
journal = {Expert Systems with Applications},
volume = {269},
pages = {126380},
year = {2025},
issn = {0957-4174},
doi = {https://doi.org/10.1016/j.eswa.2025.126380},
url = {https://www.sciencedirect.com/science/article/pii/S0957417425000028},
author = {Diego Corrêa {da Silva} and Frederico Araújo Durão}
}

@Article{Silva:2022:Protocol,
    author={da Silva, Diego Corr{\^e}a
    and Dur{\~a}o, Frederico Ara{\'u}jo},
    title={Introducing a framework and a decision protocol to calibrated recommender systems},
    journal={Applied Intelligence},
    year={2023},
    month={Oct},
    day={01},
    volume={53},
    number={19},
    pages={22044-22072},
    issn={1573-7497},
    doi={10.1007/s10489-023-04681-7},
    url={https://doi.org/10.1007/s10489-023-04681-7}
}

@inproceedings{Silva:2023:Novel,
    author={da Silva, Diego Corr{\^e}a
    and Dur{\~a}o, Frederico Ara{\'u}jo},
    title={How Novel and Unexpected the Calibrated Recommendations Are?},
    journal={AMCIS 2023},
    _organization={AMCIS},
    year={2023},
    month={Aug},
    day={10},
    volume={6},
    number={6},
    doi={https://aisel.aisnet.org/amcis2023/sig_odis/sig_odis/6 },
    url={https://aisel.aisnet.org/amcis2023/sig_odis/sig_odis/6 }
}

@article{Silva:2025:Survey,
author = {da Silva, Diego and Jannach, Dietmar},
title = {Calibrated Recommendations: Survey and Future Directions},
year = {2026},
issue_date = {September 2026},
_publisher = {Association for Computing Machinery},
_address = {New York, NY, USA},
volume = {4},
number = {3},
url = {https://doi.org/10.1145/3789266},
doi = {10.1145/3789266},
abstract = {The idea of calibrated recommendations is that the properties of the items that are suggested to users should match the distribution of their individual past preferences. Calibration techniques are therefore helpful to ensure that the recommendations provided to a user are not limited to a certain subset of the user’s interests. Over the past few years, we have observed an increasing number of research works that use calibration for different purposes, including questions of diversity, biases, and fairness. In this work, we provide a survey on the recent developments in the area of calibrated recommendations. We both review existing technical approaches for calibration and provide an overview on empirical and analytical studies on the effectiveness of calibration for different use cases. Furthermore, we discuss limitations and common challenges when implementing calibration in practice.},
journal = {ACM Trans. Recomm. Syst.},
month = mar,
articleno = {43},
numpages = {32},
keywords = {Recommender systems, calibration, survey}
}

@InProceedings{Naghiaei:2022:UnfairnessBook,
    author="Naghiaei, Mohammadmehdi and Rahmani, Hossein A. and Dehghan, Mahdi",
    editor="Boratto, Ludovico
    and Faralli, Stefano
    and Marras, Mirko
    and Stilo, Giovanni",
    title="The Unfairness of Popularity Bias in Book Recommendation",
    booktitle="Advances in Bias and Fairness in Information Retrieval",
    year="2022",
    _publisher="Springer International Publishing",
    _address="Cham",
    pages="69--81",
    _organization={Springer International Publishing}
}

@inproceedings{Abdollahpouri:2023:MinCost,
	author = {Abdollahpouri, Himan and Nazari, Zahra and Gain, Alex and Gibson, Clay and Dimakopoulou, Maria and Anderton, Jesse and Carterette, Benjamin and Lalmas, Mounia and Jebara, Tony},
	title = {Calibrated Recommendations as a Minimum-Cost Flow Problem},
	year = {2023},
	isbn = {9781450394079},
	_publisher = {Association for Computing Machinery},
	_address = {New York, NY, USA},
	url = {https://doi.org/10.1145/3539597.3570402},
	doi = {10.1145/3539597.3570402},
	booktitle = {Proceedings of the Sixteenth ACM International Conference on Web Search and Data Mining},
	pages = {571–579},
	numpages = {9},
	keywords = {personalization, recommender systems, calibration},
	_location = {Singapore, Singapore},
	_series = {WSDM '23},
    _organization={ACM International Conference on Web Search and Data Mining}
}

@inproceedings{Souza:2024,
author = {Souza, Rodrigo and Manzato, Marcelo},
title = {A Two-Stage Calibration Approach for Mitigating Bias and Fairness in Recommender Systems},
year = {2024},
isbn = {9798400702433},
_publisher = {Association for Computing Machinery},
_address = {New York, NY, USA},
url = {https://doi.org/10.1145/3605098.3636092},
doi = {10.1145/3605098.3636092},
abstract = {Popularity bias and unfairness are problems caused by the lack of calibration in recommender systems. Works that intend to reduce the effect of popularity bias do not consider the distribution of item genres/categories in the users' profiles. Other studies aim to calibrate the system to generate fair recommendations according to users' profiles, but usually are still biased towards popularity. We propose a system calibration approach based on users' preferences for different levels of popularity of items and their genres. The proposed approach works in the post-processing stage and can be combined with different recommendation models. We evaluated the system with offline experiments using one state-of-the-art dataset, three recommender algorithms, six baselines, and different metrics for popularity, fairness, and accuracy. The results indicate reduced popularity bias and improved fairness.},
booktitle = {Proceedings of the 39th ACM/SIGAPP Symposium on Applied Computing},
pages = {1659–1661},
numpages = {3},
keywords = {recommender system, popularity bias, fairness, calibration},
_location = {Avila, Spain},
_series = {SAC '24}
}

@inproceedings{Lin:2024,
author = {Lin, Kun and Mansoury, Masoud and Eskandanian, Farzad and Sabouri, Milad and Mobasher, Bamshad},
title = {Beyond Static Calibration: The Impact of User Preference Dynamics on Calibrated Recommendation},
year = {2024},
isbn = {9798400704666},
_publisher = {Association for Computing Machinery},
_address = {New York, NY, USA},
url = {https://doi.org/10.1145/3631700.3664869},
doi = {10.1145/3631700.3664869},
abstract = {Calibration in recommender systems is an important performance criterion that ensures consistency between the distribution of user preference categories and that of recommendations generated by the system. Standard methods for mitigating miscalibration typically assume that user preference profiles are static, and they measure calibration relative to the full history of user’s interactions, including possibly outdated and stale preference categories. We conjecture that this approach can lead to recommendations that, while appearing calibrated, in fact, distort users’ true preferences. In this paper, we conduct a preliminary investigation of recommendation calibration at a more granular level, taking into account evolving user preferences. By analyzing differently sized training time windows from the most recent interactions to the oldest, we identify the most relevant segment of user’s preferences that optimizes the calibration metric. We perform an exploratory analysis with datasets from different domains with distinctive user-interaction characteristics. We demonstrate how the evolving nature of user preferences affects recommendation calibration, and how this effect is manifested differently depending on the characteristics of the data in a given domain. Datasets, codes, and more detailed experimental results are available at: https://github.com/nicolelin13/DynamicCalibrationUMAP.},
booktitle = {Adjunct Proceedings of the 32nd ACM Conference on User Modeling, Adaptation and Personalization},
pages = {86–91},
numpages = {6},
keywords = {Recommender systems, calibration, preference dynamics},
_location = {Cagliari, Italy},
_series = {UMAP Adjunct '24}
}

@InProceedings{Kleinberg:2024,
author="Kleinberg, Jon
and Ryu, Emily
and Tardos, {\'E}va",
editor="Sch{\"a}fer, Guido
and Ventre, Carmine",
title="Calibrated Recommendations for Users with Decaying Attention",
booktitle="Algorithmic Game Theory",
year="2024",
_publisher="Springer Nature Switzerland",
_address="Cham",
pages="443--460",
abstract="There are many settings, including ranking and recommendation of content, where it is important to provide diverse sets of results, with motivations ranging from fairness to novelty and other aspects of optimizing user experience. One form of diversity of recent interest is calibration, the notion that personalized recommendations should reflect the full distribution of a user's interests, rather than a single predominant category---for instance, a user who mainly reads entertainment news but also wants to keep up with news on the environment and the economy would prefer to see a mixture of these genres, not solely entertainment news. Existing work has formulated calibration as a subset selection problem; this line of work observes that the formulation requires the unrealistic assumption that all recommended items receive equal consideration from the user, but leaves as an open question the more realistic setting in which user attention decays as they move down the list of results.",
isbn="978-3-031-71033-9"
}

@article{Yongsu:2024,
author = {Ahn, Yongsu and Lin, Yu-Ru},
title = {Break Out of a Pigeonhole: A Unified Framework for Examining Miscalibration, Bias, and Stereotype in Recommender Systems},
year = {2024},
issue_date = {August 2024},
_publisher = {Association for Computing Machinery},
_address = {New York, NY, USA},
volume = {15},
number = {4},
issn = {2157-6904},
url = {https://doi.org/10.1145/3650044},
doi = {10.1145/3650044},
abstract = {Despite the benefits of personalizing items and information tailored to users’ needs, it has been found that recommender systems tend to introduce biases that favor popular items or certain categories of items and dominant user groups. In this study, we aim to characterize the systematic errors of a recommendation system and how they manifest in various accountability issues, such as stereotypes, biases, and miscalibration. We propose a unified framework that distinguishes the sources of prediction errors into a set of key measures that quantify the various types of system-induced effects, at both the individual and collective levels. Based on our measuring framework, we examine the most widely adopted algorithms in the context of movie recommendation. Our research reveals three important findings: (1) Differences between algorithms: recommendations generated by simpler algorithms tend to be more stereotypical but less biased than those generated by more complex algorithms. (2) Disparate impact on groups and individuals: system-induced biases and stereotypes have a disproportionate effect on atypical users and minority groups (e.g., women and older users). (3) Mitigation opportunity: using structural equation modeling, we identify the interactions between user characteristics (typicality and diversity), system-induced effects, and miscalibration. We further investigate the possibility of mitigating system-induced effects by oversampling underrepresented groups and individuals, which was found to be effective in reducing stereotypes and improving recommendation quality. Our research is the first systematic examination of not only system-induced effects and miscalibration but also the stereotyping issue in recommender systems.},
journal = {ACM Trans. Intell. Syst. Technol.},
month = jul,
articleno = {73},
numpages = {20},
keywords = {Recommender systems, recommendations, bias, stereotype, miscalibration, overgeneralization, discrimination, system-induced effects}
}

@inproceedings{Abdollahpouri:2021,
author = {Abdollahpouri, Himan and Anderton, Jesse and Nazari, Zahra and Carterette, Ben},
title = {Target-aware Aggregate Diversification in Recommendation},
year = {2021},
isbn = {9781450383677},
_publisher = {Association for Computing Machinery},
_address = {New York, NY, USA},
url = {https://doi.org/10.1145/3450614.3461681},
doi = {10.1145/3450614.3461681},
abstract = {Businesses often deploy recommenders to help users fulfil their needs and to provide a better user experience with their platform. However, they may also need to guide users towards a certain content depending on time, situation, and business needs. For example, giving a fair exposure opportunity to less popular items provides a healthier business model in which more suppliers can survive and thrive. In this work, we explore target-aware diversification as an approach to mitigate exposure bias in a calibrated way. Provided with a target ratio for each category’s exposure, we balance this objective with the relevance of the recommended items through two main approaches: 1) diversification based only on the system’s predefined target and 2) diversification based on system’s target while taking into account the user’s tolerance for diversity. We explore the effectiveness of our proposed models on a publicly available dataset. Experimental results show that our approach can systematically diversify the recommendations towards a pre-defined target while maintaining the relevance of the recommendations to a good extent. We also conclude that the trade-off between achieving the target and maintaining relevance has a close connection with the feasibility of the defined target given the previous users’ consumption.},
booktitle = {Adjunct Proceedings of the 29th ACM Conference on User Modeling, Adaptation and Personalization},
pages = {16–21},
numpages = {6},
_location = {Utrecht, Netherlands},
_series = {UMAP '21}
}

@misc{Steffen:2012:BPR,
      title={BPR: Bayesian Personalized Ranking from Implicit Feedback},
      author={Steffen Rendle and Christoph Freudenthaler and Zeno Gantner and Lars Schmidt-Thieme},
      year={2012},
      eprint={1205.2618},
      archivePrefix={arXiv},
      primaryClass={cs.IR}
}

@inproceedings{Takacs:2011:ALS,
    author = {Tak\'{a}cs, G\'{a}bor and Pil\'{a}szy, Istv\'{a}n and Tikk, Domonkos},
    title = {Applications of the conjugate gradient method for implicit feedback collaborative filtering},
    year = {2011},
    isbn = {9781450306836},
    _publisher = {Association for Computing Machinery},
    _address = {New York, NY, USA},
    url = {https://doi.org/10.1145/2043932.2043987},
    doi = {10.1145/2043932.2043987},
    booktitle = {Proceedings of the Fifth ACM Conference on Recommender Systems},
    pages = {297–300},
    numpages = {4},
    keywords = {conjugate gradient method, collaborative filtering},
    _location = {Chicago, Illinois, USA},
    _series = {RecSys '11}
}

@article{Hubert:1985:ARI,
  author  = {Hubert, Lawrence and Arabie, Phipps},
  title   = {Comparing partitions},
  journal = {Journal of Classification},
  volume  = {2},
  number  = {1},
  pages   = {193--218},
  year    = {1985},
  doi     = {10.1007/BF01908075}
}

@article{Vinh:2010:AMI,
  author  = {Vinh, Nguyen Xuan and Epps, Julien and Bailey, James},
  title   = {Information Theoretic Measures for Clusterings Comparison: Variants, Properties, Normalization and Correction for Chance},
  journal = {Journal of Machine Learning Research},
  volume  = {11},
  pages   = {2837--2854},
  year    = {2010}
}

@article{Amigo:2009:BCubed,
  author  = {Amig{\'o}, Enrique and Gonzalo, Julio and Artiles, Javier and Verdejo, Felisa},
  title   = {A comparison of extrinsic clustering evaluation metrics based on formal constraints},
  journal = {Information Retrieval},
  volume  = {12},
  number  = {4},
  pages   = {461--486},
  year    = {2009},
  doi     = {10.1007/s10791-008-9066-8}
}

@article{Cohen:1960:Kappa,
  author  = {Cohen, Jacob},
  title   = {A Coefficient of Agreement for Nominal Scales},
  journal = {Educational and Psychological Measurement},
  volume  = {20},
  number  = {1},
  pages   = {37--46},
  year    = {1960},
  doi     = {10.1177/001316446002000104}
}

@article{Demsar:2006:Statistical,
  author  = {Dem{\v{s}}ar, Janez},
  title   = {Statistical Comparisons of Classifiers over Multiple Data Sets},
  journal = {Journal of Machine Learning Research},
  volume  = {7},
  pages   = {1--30},
  year    = {2006}
}

@article{Holm:1979:Sequentially,
  author  = {Holm, Sture},
  title   = {A Simple Sequentially Rejective Multiple Test Procedure},
  journal = {Scandinavian Journal of Statistics},
  volume  = {6},
  number  = {2},
  pages   = {65--70},
  year    = {1979}
}

@article{Schuirmann:1987:TOST,
  author  = {Schuirmann, Donald J.},
  title   = {A comparison of the Two One-Sided Tests Procedure and the Power Approach for assessing the equivalence of average bioavailability},
  journal = {Journal of Pharmacokinetics and Biopharmaceutics},
  volume  = {15},
  number  = {6},
  pages   = {657--680},
  year    = {1987},
  doi     = {10.1007/BF01068419}
}

@article{vonLuxburg:2010:Stability,
  author  = {von Luxburg, Ulrike},
  title   = {Clustering Stability: An Overview},
  journal = {Foundations and Trends in Machine Learning},
  volume  = {2},
  number  = {3},
  pages   = {235--274},
  year    = {2010},
  doi     = {10.1561/2200000008}
}

@article{Lange:2004:Stability,
  author  = {Lange, Tilman and Roth, Volker and Braun, Mikio L. and Buhmann, Joachim M.},
  title   = {Stability-Based Validation of Clustering Solutions},
  journal = {Neural Computation},
  volume  = {16},
  number  = {6},
  pages   = {1299--1323},
  year    = {2004},
  doi     = {10.1162/089976604773717621}
}

@article{Nadeau:2003:Inference,
  author  = {Nadeau, Claude and Bengio, Yoshua},
  title   = {Inference for the Generalization Error},
  journal = {Machine Learning},
  volume  = {52},
  number  = {3},
  pages   = {239--281},
  year    = {2003},
  doi     = {10.1023/A:1024068626366}
}

@inproceedings{Ester:1996:DBSCAN,
  author    = {Ester, Martin and Kriegel, Hans-Peter and Sander, J{\"o}rg and Xu, Xiaowei},
  title     = {A Density-Based Algorithm for Discovering Clusters in Large Spatial Databases with Noise},
  booktitle = {Proceedings of the Second International Conference on Knowledge Discovery and Data Mining (KDD)},
  pages     = {226--231},
  year      = {1996}
}

\section{Biography Section}
 \vspace{-10pt}
\begin{IEEEbiography}[{\includegraphics[width=1in,height=1.2in,clip,keepaspectratio]{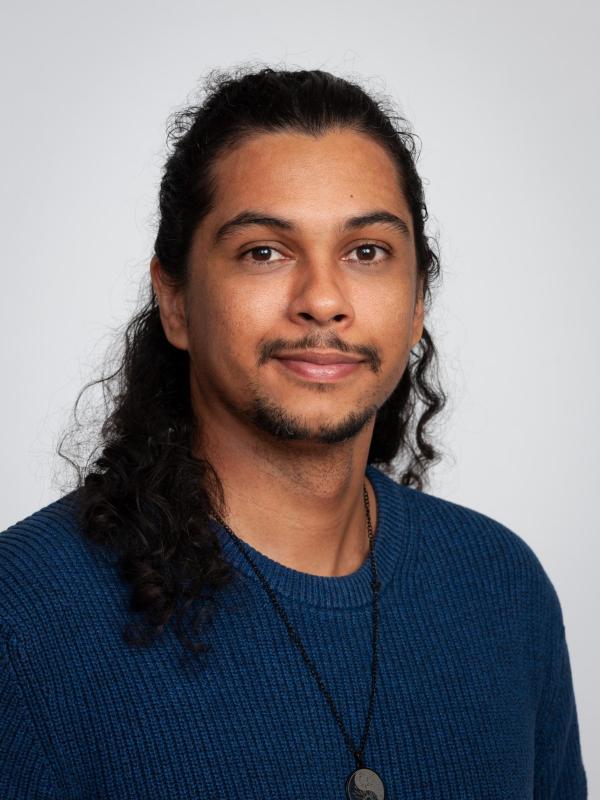}}]{Diego Corr{\^e}a da Silva}
Diego Corr{\^e}a da Silva is a Dr. in Computer Science at the Federal University of Bahia. He holds B.Sc. and M.Sc. degrees in Computer Science from the Federal University of Bahia. His main research interests include recommender systems, machine learning, smart homes, fairness, and decision-making. Contact him at diego.correa@ufba.br or diego.correa@aau.at.
\end{IEEEbiography}

\begin{IEEEbiography}[{\includegraphics[width=1in,height=1.2in,clip,keepaspectratio]{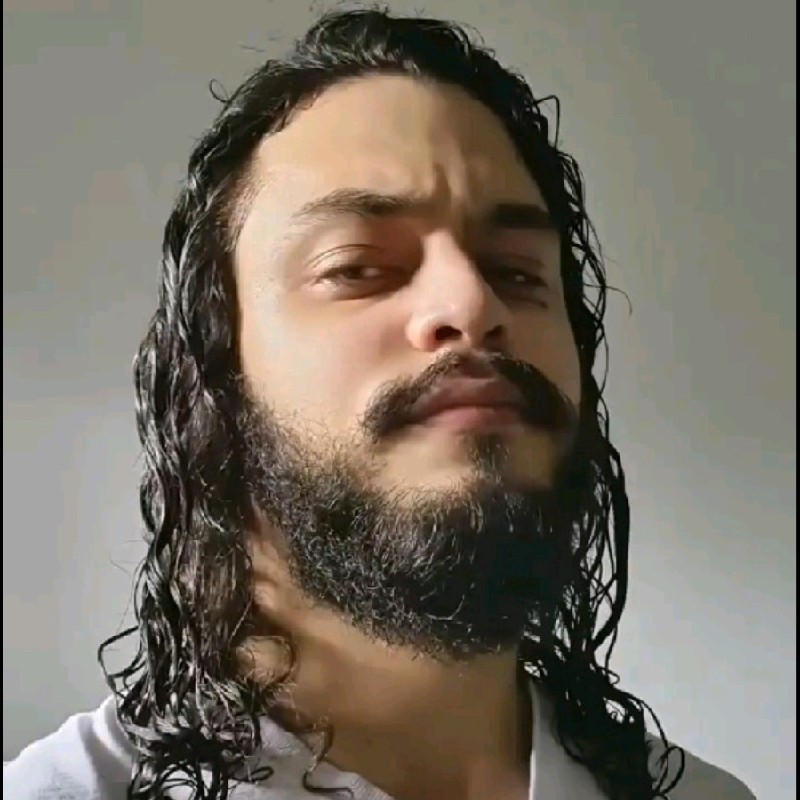}}]{Denis Robson Dantas Boaventura}
Denis Boaventura is a researcher and Ph.D. student in Computer Science at the Federal University of Bahia. His research interests include recommender systems, machine learning, smart environments, reinforcement learning, attention, and transformers. Contact him at denis.boaventura@ufba.br.
\end{IEEEbiography}

\begin{IEEEbiography}[{\includegraphics[width=1in,height=1.2in,clip,keepaspectratio]{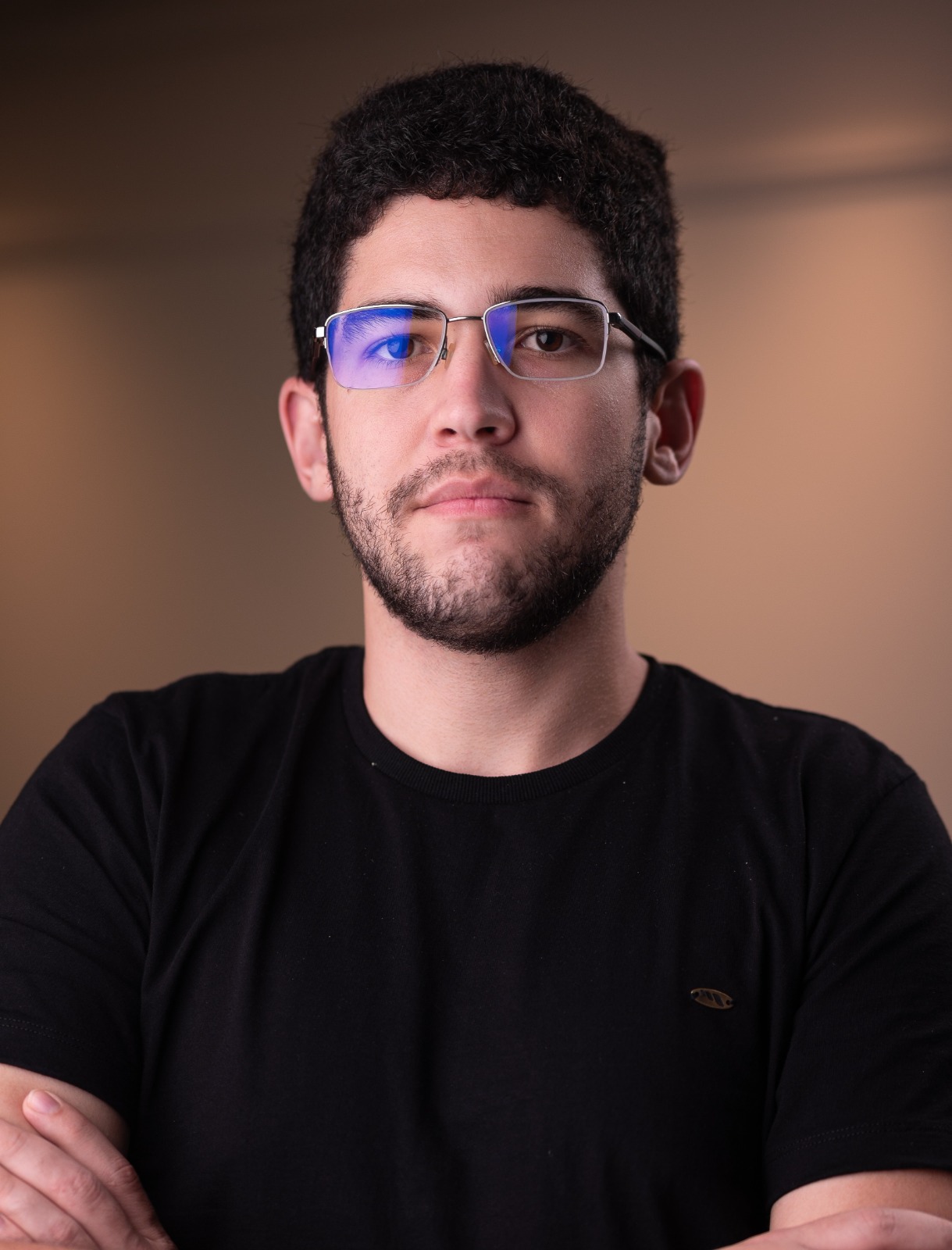}}]{Mayki dos Santos Oliveira}
Mayki dos Santos Oliveira is a PhD student in Computer Science at the Federal University of Bahia (UFBA), where he is a member of RECSYS Labs. His main research areas include recommender systems, machine learning, and smart homes. Contact him at maykioliveira@ufba.br.
\end{IEEEbiography}

\begin{IEEEbiography}[{\includegraphics[width=1in,height=1.2in,clip,keepaspectratio]{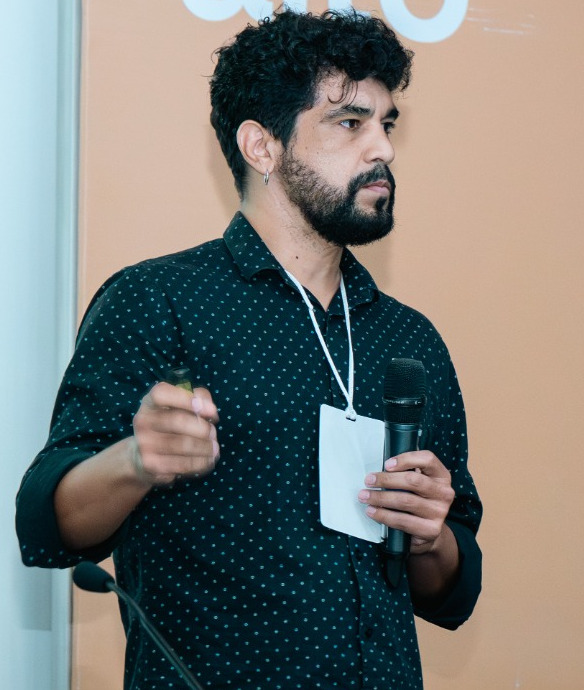}}]{Eduardo Ferreira da Silva}
Eduardo Ferreira is a Ph.D. student in Computer Science at the Federal University of Bahia. His research interests include recommender systems, machine learning, deep learning, and natural language processing. Contact him at eduardoferreira@ufba.br.
\end{IEEEbiography}

\begin{IEEEbiography}[{\includegraphics[width=1in,height=1.2in,clip,keepaspectratio]{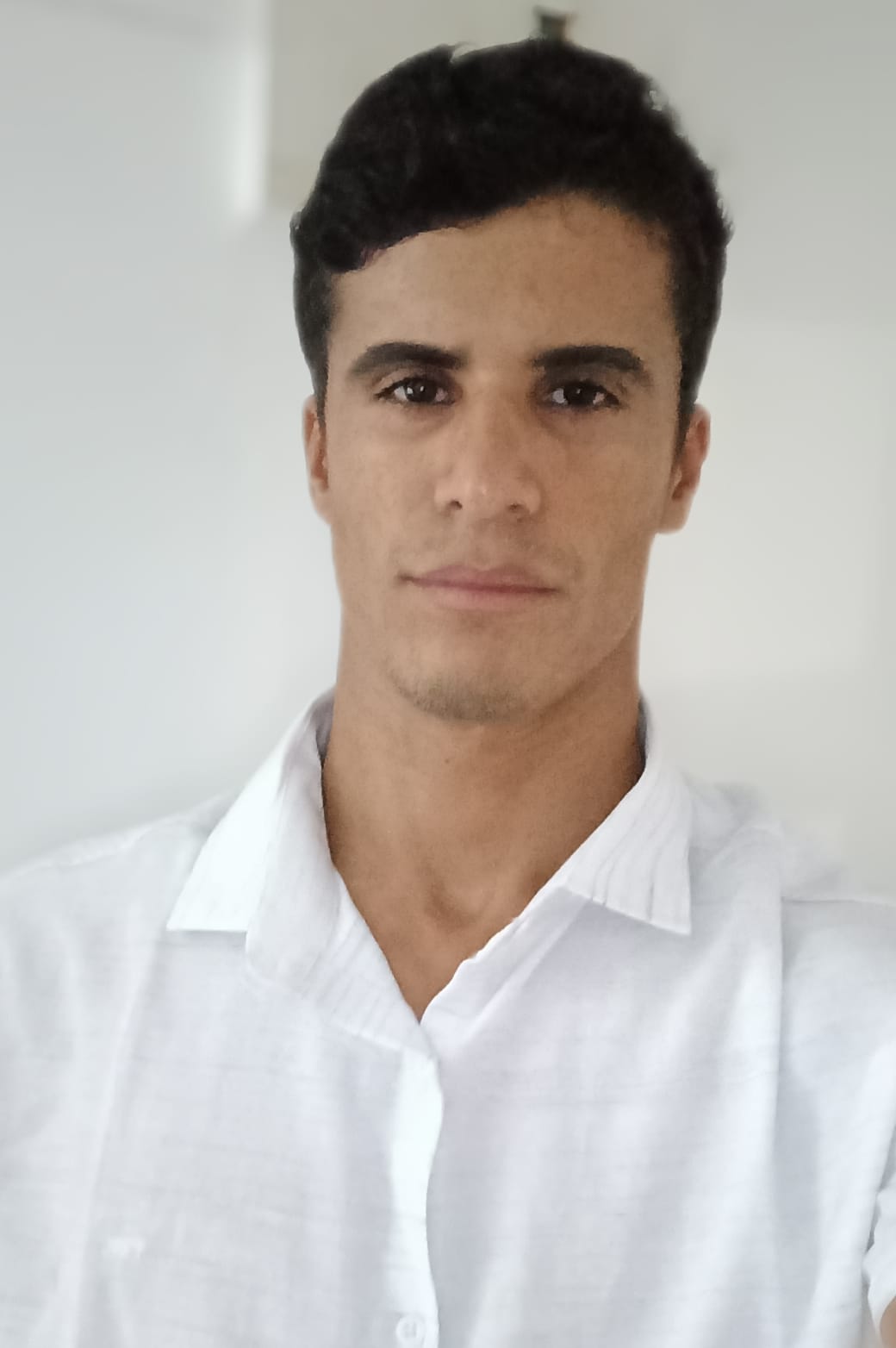}}]{Joel Machado Pires}
Joel Machado Pires is a PhD student at the Federal University of Bahia (UFBA), where he participates in RECSYS Lab. He has experience in Machine Learning and Software Development, with applications in computer vision, forecasting, and recommendation systems. His current research field is reliability in recommender systems.
\end{IEEEbiography}

\begin{IEEEbiography}[{\includegraphics[width=1in,height=1.2in,clip,keepaspectratio]{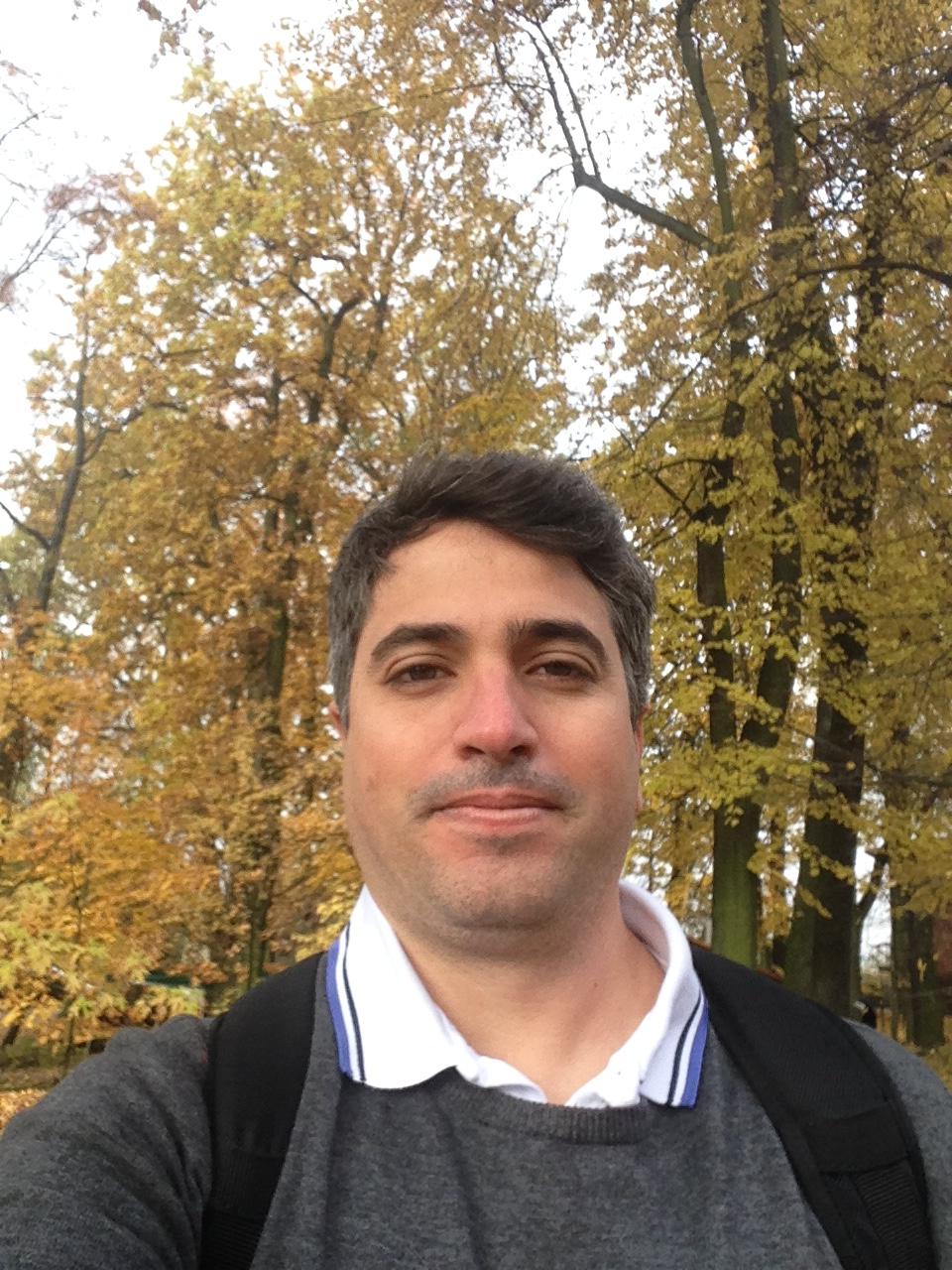}}]{Frederico Araújo Durão}
Frederico Araújo Durão is an associate professor at the Federal University of Bahia (UFBA), where he leads the RecSys Lab. His main research areas include: Recommender Systems, Web Engineering, and Semantic Web.
\end{IEEEbiography}
\vfill

\end{document}